\documentclass[journal,draftcls,onecolumn,12pt,twoside]{IEEEtran}
\usepackage{cite}
\usepackage{amsmath, amsthm, amsfonts, amssymb}
\newtheorem{theorem}{Theorem}
\newtheorem{proposition}{Proposition}
\newtheorem{corollary}{Corollary}

\newtheorem{lemma}{Lemma}
\theoremstyle{definition}
\newtheorem{remark}{Remark}

\usepackage[hang,flushmargin]{footmisc}
\usepackage[linesnumbered,ruled]{algorithm2e}
\usepackage{bbm}
\usepackage{bm}
\usepackage{array}
\usepackage{textcomp}
\usepackage{stfloats}
\usepackage{url}
\usepackage{verbatim}
\usepackage{graphicx}
\usepackage{setspace}
\usepackage{subfigure}%
\usepackage{graphicx}
\usepackage{float}%
\usepackage{booktabs}
\usepackage{multirow}
\usepackage{array}
\usepackage{enumerate}
\usepackage{bbm}
\usepackage{textcomp}
\usepackage{xcolor}
\usepackage[colorlinks=true,
            linkcolor=blue,
            citecolor=blue,
            urlcolor=black]{hyperref}
\usepackage{stfloats}
\usepackage{verbatim}
\usepackage{tikz}
\usepackage{soul}
\usepackage{pifont}
\usepackage{amsmath}   
\usepackage{amsthm}
\usepackage{tabularx}
\usepackage{enumitem}
\usepackage{booktabs}   
\usepackage{siunitx}    
\usepackage{amsmath}   
\usepackage{makecell}
\usepackage{multirow}
\usepackage[normalem]{ulem}

\usepackage{xfrac}
\usepackage{nicefrac}
\usetikzlibrary{
    arrows.meta,
    positioning,
    calc
}
\usepackage{booktabs}
\usepackage{longtable}

\begin{document}

\title{Age of Information in Random Access Channels Without Feedback}
\author{Yuqing Zhu, Yan Lin, Yuan-Hsun Lo, Kenneth W. Shum, and Yijin Zhang

\thanks{\quad 
This work was supported in part by the National Natural Science Foundation of China under Grant 62071236 and in part by the National Science and Technology Council of Taiwan under Grants NSTC 114-2628-M-153-001-MY3.
(\emph{Corresponding author: Yijin Zhang}.)}
\thanks{\quad Y.~Zhu, Y.~Lin, and Y.~Zhang are with the School of Electronic and Optical Engineering, Nanjing University of Science and Technology, Nanjing (e-mail: \{yuqing.zhu; yanlin\}@njust.edu.cn; yijin.zhang@gmail.com).}
\thanks{\quad Y.-H.~Lo is with the Department of Mathematical Sciences, National Chengchi University, Taipei (e-mail: yhlo0830@gmail.com).}
\thanks{\quad K.~W.~Shum is with the School of Science and Engineering, The Chinese University of Hong Kong (Shenzhen), Shenzhen (e-mail: wkshum@cuhk.edu.cn).}
}

\maketitle

\begin{abstract}
This paper investigates the potential of prioritizing users to reduce the average age of information (AAoI) in feedback-free random access where a finite number of $N$ users share an unreliable channel with a fixed channel error probability $\varepsilon < 1$.
We consider a general backoff-ALOHA-type  (GBA) protocol, 
where each user, after a transmission, remains silent for a backoff period of a random number of slots, drawn from an arbitrary distribution with finite moments of all orders, and then attempts to transmit with a constant probability in each slot until the next transmission.
Exploiting the GBA's intrinsic behavior properties revealed by a Markovian analysis, we propose an inter-transmission-based decomposition for graphical analysis of the AAoI. 
Using this decomposition instead of the conventional inter-success-based decomposition, we establish an exact AAoI analysis with lower computational complexity, and establish an asymptotic AAoI analysis with a more tractable structural basis. 
Furthermore, we establish a closed-form expression for the scaling of the minimum achievable asymptotic AAoI with $N$ and a set of closed-form sufficient conditions on the access parameters for achieving it.
In particular, when $\varepsilon=0$, 
this minimum scales as $2.156N$, which stands in contrast to $eN$ in the slotted ALOHA and $1.417N$, $eN/2$ in existing feedback-based age-aware protocols.
We establish two lower bounds on the AAoI achievable under feedback-free random access, showing that the residual gap between the scaling and the second bound (under the conflict-free transmission rate limit $1/e$) is confined to $[0.796, 0.859)$ for all $\varepsilon < 1$.
Simulation results show that, when applied to finite-$N$ networks, asymptotically optimal GBA exhibits superior AAoI performance relative to existing feedback-free protocols.

\end{abstract}


\section{Introduction}

\subsection{Background}
In real-time Internet-of-Things (IoT) applications, such as industrial monitoring, intelligent transportation, and remote sensing, timely delivery of information is critical. 
To measure the information freshness in such applications, age of information (AoI), defined as the time elapsed since the generation of the most recently received update~\cite{2011Minimizing}, has emerged as a fundamental metric for communication systems.
Because these applications usually involve a massive number of users sharing limited wireless resources, there is a strong need to design simple, efficient and scalable medium access control (MAC) protocols for maintaining low AoI.

In large-scale IoT systems, centralized scheduling protocols~\cite{Liu2025TCOM, Zou2026ToN, Wang2026TMC} typically require substantial signaling overhead, making them often impractical to implement.
So, it is desirable to design random access protocols~\cite{Yavascan2021JSAC, Chen2022TIT, Zhu2025Tcom, Zhang2026tcom, Yates2017ISIT, Munari2022GLOBECOM, Zhu2026ICC, Buratto2025CL, Ngo2025Tcom, Fantcom2025} that allow users to make distributed transmission decisions and investigate how to optimize access strategies so as to minimize the average AoI (AAoI).
Three mutually intertwined challenges hinder the realization of this objective: 
\begin{itemize}
    \item how to prioritize users, in a distributed manner, whose transmissions are most beneficial for AoI reduction upon successful delivery?
    \item how to characterize the intricate temporal dynamics of AoI, which arise from uncoordinated access behaviors, distributed user prioritization, random wireless fading, and the coupling among users?
    \item how to optimize the corresponding access parameters in an easily implementable manner?
\end{itemize}

Obviously, feedback availability has a significant impact on these challenges.
Most existing studies on random access assumed that each user can make access decisions based on some form of feedback, especially the transmission outcomes, which enable each user to keep track of its own instantaneous AoI~\cite{Yavascan2021JSAC, Chen2022TIT,  Zhu2025Tcom, Zhang2026tcom}.
However, implementing such feedback may be costly for long-distance, short-packet, or energy-constrained communication systems, especially in terms of AoI. 
This calls for a fundamentally different design philosophy: access decisions can no longer be based on feedback, but must instead be induced from locally available knowledge that is statistically related to AoI.
Consequently, this difference necessitates rethinking not only protocol design but also analysis and optimization of the AAoI.

\subsection{Related Work and Motivation}
\label{sec: Related Work and Motivation}

Recently, a few studies have begun to investigate this issue.
A pioneering study~\cite{Yates2017ISIT} provided a closed-form approximation of the optimal transmission probabilities for the slotted ALOHA, where each user adopts a certain transmission probability in each slot, and showed that, in symmetric systems, the AAoI achieved by the slotted ALOHA is approximately $2e$ times that achieved by centralized scheduling. 
Then,~\cite{Munari2022GLOBECOM, Buratto2025CL, Ngo2025Tcom, Fantcom2025, Zhu2026ICC} investigated how to improve the AAoI performance over the slotted ALOHA by introducing different forms of user prioritization not relying on feedback.
Generally, these existing schemes can be classified into two broad categories according to whether a backoff mechanism is employed.

The first category, represented by~\cite{Munari2022GLOBECOM, Zhu2026ICC}, considers ALOHA-type schemes: each user attempts to transmit in each slot with a probability computed adaptively from locally available knowledge.
In~\cite{Munari2022GLOBECOM}, the transmission probability is adapted based solely on whether a fresh update is generated in the current slot.
The simplicity of this prioritization makes closed-form optimal solutions attainable, but confines the scheme's effectiveness to sporadic traffic.
To achieve lower AAoI than~\cite{Munari2022GLOBECOM} by prioritizing users using more locally available knowledge, the transmission probability in~\cite{Zhu2026ICC} is adapted based on the number of transmissions of the freshest update, the generation time of the freshest update, and the generation time of the last transmitted update.
However, due to the intricate form of the designed transmission-probability function, the approximate analysis therein enjoys acceptable accuracy only for sporadic traffic.

The second category, represented by~\cite{Buratto2025CL, Ngo2025Tcom, Fantcom2025}, considers backoff-ALOHA-type schemes: after its most recent transmission, each user remains silent for a backoff period, and then attempts to transmit with a constant probability in each slot until the next transmission.
A geometric backoff mechanism is adopted in~\cite{Buratto2025CL, Ngo2025Tcom, Fantcom2025} for the generate-at-will (GAW) and Bernoulli traffic, respectively.
However, the resulting prioritization makes it possible for a user with a shorter backoff period to attempt to transmit earlier, which limits the AAoI reduction.
To overcome this weakness, under the GAW traffic,~\cite{Fantcom2025} proposed the WaG protocol that adopts a deterministic backoff mechanism,  
which ensures that the longer a user has been idle, the earlier it attempts to transmit.
Moreover, owing to its deterministic backoff property, the WaG is expected to lower the variability of inter-transmission intervals, which is beneficial to reducing the AAoI. 
However, deterministic backoff in turn induces stronger temporal dependence among users, which is difficult to track.
As such,~\cite{Fantcom2025} resorted to an approximate AAoI analysis by characterizing the mean and the temporal variance of the delivery process with the aid of a Brownian motion process.

This paper focuses on the GAW traffic and backoff-ALOHA-type schemes for feedback-free random access. 
Three considerations motivate this choice.
\begin{itemize}

    \item First, the GAW is the most widely adopted traffic setting in the AoI literature~\cite{Yates2017ISIT, Yavascan2021JSAC, Fantcom2025, Buratto2025CL}. 
    Because each user determines when an update is generated, the GAW can be viewed as the saturation limit of exogenous arrivals
    and has served as the canonical setting in which the fundamental limits of the slotted ALOHA~\cite{Yates2017ISIT} and feedback-based protocols~\cite{Yavascan2021JSAC, Chen2022TIT} were established.
    Adopting the GAW model therefore enables our results to be compared directly against them.
    
    \item Second, backoff-ALOHA-type schemes~\cite{Buratto2025CL, Ngo2025Tcom, Fantcom2025} are better suited to the GAW traffic than ALOHA-type schemes~\cite{Munari2022GLOBECOM, Zhu2026ICC} because adopting a backoff mechanism not only reduces the local state to a single scalar in contrast to the multiple local quantities required by~\cite{Zhu2026ICC}, which in principle makes a comprehensive investigation attainable, but also induces a natural prioritization among users.

    \item Third, backoff-ALOHA-type schemes remain far from fully investigated.
    Prior studies~\cite{Buratto2025CL, Ngo2025Tcom, Fantcom2025} are each confined to their own backoff rules, and no unified analytical framework has been established to accommodate a general backoff rule. 
    Even within this limit, however, they identified neither the best AAoI attainable nor the parameters achieving it. 
    More importantly,~\cite{Buratto2025CL, Fantcom2025} assumed ideal channel conditions and neglected the impact of channel errors, which are inevitable in practical systems.
    Consequently, the influence of a backoff mechanism on the AAoI remains systematically uncharacterized, and even the most basic design question is left open: which backoff rule is most favorable for the AAoI, and what is the best AAoI it can attain?
    More broadly, it is still unknown how closely an optimal backoff rule can approach the fundamental limit of feedback-free random access.

\end{itemize}

Note that backoff mechanisms have also been considered in feedback-based random access~\cite{Mollahosseini2024TMC, Buratto2025CL}, but their analyses do not carry over to the feedback-free case, since the available information and the coupling among users differ.
The impact of zero feedback has also been studied in AoI-oriented downlink scheduling~\cite{Feng2021tcom, Munari2025TCOM, Zhu2026tcom}, but the involved scheme design approaches differ fundamentally from those for random access since they do not need to consider collisions.

\subsection{Contributions}

Under this motivation, to investigate the potential to reduce the AAoI through prioritizing users in feedback-free random access, we provide exact and asymptotic analyses of a general backoff-ALOHA-type (GBA) protocol for $N$ users sharing an unreliable channel with a fixed error probability $\varepsilon\in[0,1)$.
In the GBA, each user remains silent for a backoff period of $H$ slots after a transmission, with $H$ being a random variable drawn from an arbitrary distribution with finite moments of all orders,  
and then attempts to transmit with a constant probability $p$ in each slot until the next transmission.
Also, we establish lower bounds on the AAoI achievable under feedback-free random access and provide a gap analysis.
The main contributions of our work, positioned against the most closely related work~\cite{Buratto2025CL, Chen2022TIT, Ngo2025Tcom, Yates2017ISIT, Fantcom2025, Yavascan2021JSAC, Zhu2026tcom}, are summarized as follows.
\textit{Collectively, they not only theoretically quantify the gain of introducing a backoff mechanism and the penalty incurred by the absence of feedback, but also provide simple practical solutions for protocol design without feedback.}

\begin{itemize}[leftmargin=*]

    \item 
    \textbf{AAoI Decomposition:}
    Exploiting its unique structural properties revealed by a Markovian analysis, we propose an inter-transmission-based decomposition for the graphical analysis of the AAoI under the GBA, $\Delta_\mathrm{GBA}$ (Theorem~\ref{thm: decomposition of AoI}).
    Compared with the commonly used inter-success-based decomposition~\cite{Munari2022GLOBECOM, Buratto2025CL, Ngo2025Tcom, Fantcom2025}, 
    our decomposition does not require jointly tracking the states of all the users, which not only offers lower computational complexity of the exact analysis, but also offers a more tractable structural basis that facilitates the asymptotic analysis.

    \item
    \textbf{Exact Analysis:} 
    Building on this decomposition, we establish a closed-form expression for $\Delta_\mathrm{GBA}$ in finite-$N$ networks (Theorem~\ref{thm:exact_expression_random}), which remains computationally demanding for large $N$ despite its complexity reduction.

    \item 
    \textbf{Asymptotic Analysis:}
    We characterize the limiting behavior of the instantaneous success probability of a tagged user, denoted by $Q_t$, as $N \to \infty$, in the stationary regime (Lemma~\ref{lemma:asymptotic_success_prob_random}).
    Then, building on the proposed decomposition, 
    we derive a closed-form expression for $\lim_{N\to\infty} \nicefrac{\Delta_\mathrm{GBA}}{N}$ for the cases where $Q_t - \mathbb E[Q_t] \xrightarrow[N \to \infty]{\text{Pr}} 0$ (Theorem~\ref{theorem.asymptotic_NAAoI_cases_random}),
    and derive a lower bound on $\liminf_{N\to\infty} \nicefrac{\Delta_\mathrm{GBA}}{N}$ for the remaining cases (Theorem~\ref{thm:case2_aoi_penalty_random}).
    Here, $\xrightarrow{\text{Pr}}$ denotes convergence in probability.

    \item 
    \textbf{Scaling Laws:}
    Let $\Delta^*_\mathrm{GBA}$ denote the minimum AAoI achievable in the GBA.
    Based on the asymptotic analysis, we establish $\lim_{N\to\infty}\nicefrac{\Delta^*_\mathrm{GBA}}{N}=\nicefrac{ -1 }{ 2W_0 \left( \frac{\varepsilon-1}{2e} \right) }$ where $W_0(\cdot)$ denotes the principal branch of the Lambert $W$ function~\cite{Corless1996Lambert}, and a set of closed-form sufficient conditions on the access parameters $H$ and $p$ for achieving it (Theorem~\ref{thm:asymptotic_optimal_random_backoff}).
    In particular, when $\varepsilon=0$, 
    $\lim_{N\to\infty}\nicefrac{\Delta^*_\mathrm{GBA}}{N}=2.156$
    (Corollary~\ref{cor:no_channel_erasures}), 
    which stands in contrast to $e$ in the slotted ALOHA~\cite{Yates2017ISIT}, $1.417$ in the TA~\cite{Yavascan2021JSAC} (a feedback-based age-aware protocol with a fixed transmission probability), and $e/2$ in the SAT~\cite{Chen2022TIT} (another feedback-based age-aware protocol with a dynamic transmission probability).
    Note that this comparison, however, does not account for the channel time consumed by feedback~\cite{Munari2025TCOM}, potentially making the GBA a more favorable choice in systems with significant feedback overhead.
    Moreover, as shown in Table~\ref{TABLE: comparison of optimized parameters}, asymptotically optimal GBA satisfying the sufficient conditions in Theorem~\ref{thm:asymptotic_optimal_random_backoff} suffers only a \(3.23\%\) throughput loss relative to $1/e$, while requiring $14.5\%$ and $23.2\%$ fewer transmissions than~\cite{Yates2017ISIT, Yavascan2021JSAC}, respectively, making it attractive for energy-constrained networks.
Note that none of~\cite{Yates2017ISIT,Yavascan2021JSAC,Chen2022TIT} considered $\varepsilon>0$.

\begin{table}[!ht]
\centering
\small
\caption{
\textbf{
Performance metrics achieved by different protocols with AoI-optimal parameters\\ under $\varepsilon = 0$ when $N \to \infty$.\\
($\Delta^*$: minimum achievable AAoI, $\lambda^o$: the expected number of transmissions per slot, $\theta^o$: throughput)
}
} 
\label{TABLE: comparison of optimized parameters}
\footnotesize
\begin{tabular}{ p{0.35\textwidth}p{0.1\textwidth}p{0.1\textwidth}p{0.1\textwidth} } 
\toprule
\textbf{Protocol}  & \textbf{$\lambda^o$} & \textbf{$\Delta^*/N$}   &\textbf{$\theta^o$} \\
\midrule
 Slotted ALOHA (zero/perfect feedback)~\cite{Yates2017ISIT}    &  1 & $e$  &  $1/e$  \\
 GBA (zero feedback, Cor.~\ref{cor:no_channel_erasures})  & 0.768  & 2.156 & 0.356 \\
 TA (acknowledgments)~\cite{Yavascan2021JSAC}     & 0.898  & 1.417  & 0.366  \\
 SAT (collision/nocollision feedback)~\cite{Chen2022TIT} &- & ${e}/{2}$ &- \\
\bottomrule
\end{tabular}
\end{table}

\item 
    \textbf{Scheme Design:}
     Guided by the sufficient conditions in Theorem~\ref{thm:asymptotic_optimal_random_backoff}, we design asymptotically optimal GBA using, for instance, a window-based discrete uniform or truncated discrete Gaussian backoff mechanism.
    Simulation results show that, when applied to finite-$N$ networks, such GBA outperforms existing feedback-free protocols~\cite{Yates2017ISIT, Buratto2025CL, Ngo2025Tcom, Fantcom2025} and performs almost the same as the WaG with the approximately optimal access parameters~\cite{Fantcom2025}. 
    Note that whereas those parameters of the WaG~\cite{Fantcom2025} must be found by an exhaustive numerical grid search, ours have simple closed forms with $\mathcal{O}(1)$ computational complexity.
    In addition, since the deterministic backoff in the WaG~\cite{Fantcom2025} can be seen as a particular case of window-based discrete uniform backoff, our work not only provides asymptotically optimal parameters for the WaG~\cite{Fantcom2025}, 
    but also gives, from an asymptotic standpoint, a theoretical explanation for why the WaG performs well in terms of AoI~\cite{Fantcom2025}.
    Our work also identifies that other popular backoff mechanisms, such as discrete uniform~\cite{Hu2022TWC}, geometric~\cite{Buratto2025CL, Fantcom2025, Ngo2025Tcom}, and truncated geometric~\cite{Cordeschi2024ToN}, fail to satisfy the conditions in Theorem~\ref{thm:asymptotic_optimal_random_backoff}, which justifies their unremarkable AoI performance.

\item 
    \textbf{Lower Bounds and Gap Analysis:} To assess how well the protocol structure of the GBA is designed relative to other possible protocols, we establish two lower bounds on the AAoI achievable under feedback-free random access.
    The first is derived based on a problem relaxation related to our recent work~\cite{Zhu2026tcom} where all the users are perfectly coordinated, yet no feedback is provided (Theorem~\ref{thm:bound1}), while the second further accounts for the conflict-free transmission rate limit $(1-\nicefrac{1}{N})^{N-1}$ when all the users satisfy certain technical conditions (Prop.~\ref{thm:bound2}).
    As summarized in Table~\ref{TABLE: comparison of bounds} for $N\to\infty$, in contrast to the existing bounds in~\cite{Kadota2018ACM, Ceran2021JSAC, Chen2022TIT}, ours explicitly account for the impact of zero feedback through the factor $\nicefrac{1+\varepsilon}{1-\varepsilon}$.
    Moreover, we quantify that the residual gap between $\lim_{N\to\infty}\nicefrac{\Delta^*_\mathrm{GBA}}{N}$ and the second bound lies in $\big[ \nicefrac{-1}{2W_0(\frac{-1}{2e})} - \nicefrac{e}{2}, \nicefrac{e-1}{2} \big) \approx \big[ 0.796, 0.859\big)$ for all $\varepsilon \in [0, 1)$ (Prop.~\ref{prop:gap}).

\end{itemize}

\begin{table}[!ht]
\centering
\small
\caption{
\textbf{
$\lim_{N\to\infty}\nicefrac{\Delta^*_\mathrm{GBA}}{N}$ and corresponding lower bounds in random access for $\varepsilon\in[0,1)$.
}
} 
\label{TABLE: comparison of bounds}
\footnotesize
\renewcommand{\arraystretch}{0.75}
\begin{tabular}{ p{0.43\textwidth}p{0.1\textwidth}p{0.1\textwidth} } 
\toprule
\textbf{Protocol/Bound}  & {$\varepsilon=0$} & {$\varepsilon \in [0,1) $}   \\
\midrule
 GBA (Thm.~\ref{thm:asymptotic_optimal_random_backoff})    & $2.156$   &  $\dfrac{ -1 }{ 2W_0 \left( \frac{\varepsilon-1}{2e} \right) }$  \\ \\
 Lower Bound (zero feedback, Thm.~\ref{thm:bound1})  & $\dfrac{1}{2}$  & $\dfrac{1+\varepsilon}{2(1-\varepsilon)}$ \\ \\
 Lower Bound (zero feedback, conflict-free transmission rate limit: $\nicefrac{1}{e}$, Prop.~\ref{thm:bound2})  & $\dfrac{e}{2}$  & $\dfrac{e(1+\varepsilon)}{2(1-\varepsilon)}$ \\ 
Lower Bound (perfect feedback, based on~\cite{Kadota2018ACM, Ceran2021JSAC})  & $\dfrac{1}{2}$  & $\dfrac{1}{2(1-\varepsilon)}$ \\ \\
 Lower Bound (idle/success/collision feedback, conflict-free transmission rate limit: $0.568$)~\cite{Chen2022TIT, Kadota2018ACM, Ceran2021JSAC} &$0.88$ & $\dfrac{0.88}{1-\varepsilon}$  \\
\bottomrule
\end{tabular}
\end{table}

The rest of the paper is organized as follows.
We start in Section~\ref{sec: SystemModel} by setting up the system model.
In Section~\ref{Sec: Markovian Modeling and AoI Decomposition}, we derive an AAoI decomposition based on a Markovian analysis of the GBA.
Sections~\ref{sec: Exact AoI Analysis} and~\ref{sec: Asymptotic AoI Analysis} provide exact and asymptotic AAoI analyses for the GBA, respectively.
In Section~\ref{sec: Asymptotic Scaling Under Optimal Access}, we derive the scaling of the minimum achievable asymptotic AAoI of the GBA with the network size and propose asymptotically optimal GBA schemes. 
Two lower bounds on the AAoI achievable under feedback-free random access and a gap analysis are provided in Section~\ref{sec:bound}.
Numerical results are provided in Section~\ref{sec: numerical results}. 
We draw the conclusions in Section~\ref{sec: conclusions}.

\textit{Notation conventions:}
We use $\mathbf I$, $\mathbf 0$, and $\mathbf 1$ to denote the identity matrix, the all-zero vector, and the all-one vector, respectively, with the dimension omitted when it is clear from the context. 
The indicator function is denoted by $\mathbbm 1_{\{\cdot\}}$. 
Probability, expectation, and variance are denoted by $\Pr(\cdot)$, $\mathbb E[\cdot]$, and $\operatorname{Var}[\cdot]$, respectively.

\section{System Model}  
\label{sec: SystemModel}

\subsection{Network Description}  
\label{sec: Network description}

Consider a globally synchronized uplink system comprising an access point (AP) and a finite number of $N$ users indexed by $\mathcal{N} \triangleq \{1, 2, \ldots, N\}$.
The channel time is divided into equal-length slots, indexed by $t \in \mathbb{N}_0$.
We adopt the GAW model~\cite{Yates2017ISIT, Yavascan2021JSAC, Fantcom2025, Buratto2025CL}: a user generates a single-slot packet for reporting the sensed status at the beginning of a slot, if it decides to transmit in this slot.
To maintain information freshness, any newly generated packet at each user immediately replaces the older one.

Let $D_{n,t} \in \{0, 1\}$ denote the transmission decision of user $n$ in slot $t$, where $D_{n,t} = 1$ if user $n$ transmits at the beginning of slot $t$ and $D_{n,t} = 0$ otherwise.
Let $S_{n,t} \in \{0, 1\}$ denote the transmission outcome of user $n$ in slot $t$, where $S_{n,t} = 1$ if the packet of user $n$ is successfully transmitted in slot $t$ and $S_{n,t} = 0$ otherwise.
Over the shared unreliable wireless channel, if user $n$ transmits without collision, i.e., $D_{n,t} = 1$ and $\sum_{n' = 1}^{N} D_{n',t} = 1$, we have $S_{n,t} = 1$ with fixed probability $1 - \varepsilon$, where $\varepsilon \in [0, 1)$ denotes the channel error probability; otherwise, $S_{n,t} = 0$.

\textit{Zero Feedback Assumption: } 
No feedback is provided by the AP to any user; in particular, the transmission outcomes are never known to any user. 
In addition, no channel observations are available. 
So, at the beginning of each slot $t$, user $n$ is aware only of its own past transmission decisions $\{D_{n,t'}\}_{t'=0}^{t-1}$.

\subsection{AoI Evolution}
\label{Performance Metrics Evolution}

Denote the AoI of user $n$ at the beginning of slot $t$ by $A_{n,t}$, which measures the number of slots elapsed since the generation moment of its most recently successfully transmitted packet.
If user $n$ successfully transmits in slot $t$, its AoI will be set to one at the beginning of slot $t + 1$; otherwise, its AoI will increase by one.
Then, the evolution of $A_{n,t}$ with $A_{n,0} = 1$ is given by
\begin{equation}
    \label{eq:Evolution_AoI}
    A_{n,t+1} =
    \begin{cases}
        1,            & \text{if } S_{n,t} = 1,\\
        A_{n,t} + 1,  & \text{if } S_{n,t} = 0.
    \end{cases}
\end{equation}

We define the Infinite-Horizon Time-Average Expected AoI of user $n$ as
\begin{equation}
    \label{eq: Deltan}
    \Delta_n \triangleq
    \lim_{T \to \infty}
    \mathbb{E} \left[ \frac{1}{T} \sum_{t = 0}^{T - 1} A_{n,t} \right],
\end{equation}
where the expectation is taken with respect to the randomness of the transmission decisions and outcomes.
Then, the AAoI of the network is defined as
\begin{equation}
    \label{eq: Delta}
    {\Delta} \triangleq
    \frac{1}{N} \sum_{n = 1}^{N} {\Delta_n}.
\end{equation}

\subsection{Access Protocol}
\label{sec: protocol design}

\begin{figure}[!htbp]
    \centering
    \includegraphics[width = 5in]{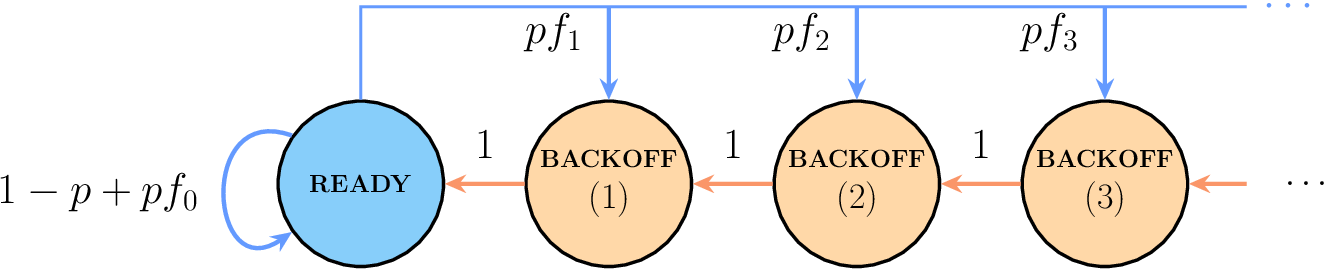}
    \caption{Illustration of the state transition diagram of a generic user under the GBA protocol.}
    \label{fig: backoff_policy}
\end{figure}

Let $H$ denote a random variable taking values in $\mathbb{N}_0$, with finite moments of all orders,
i.e., $\mathbb E[H^r] < \infty$ for each $r \in \mathbb{Z}^+$.
The corresponding probability mass function is $(f_h)_{h \in \mathbb{N}_0}$, where $f_h \triangleq \Pr(H = h) \ge 0$ for each $h \in \mathbb{N}_0$ and $\sum_{h \in \mathbb{N}_0 } f_h = 1$.
With the random variable $H$, as illustrated in Fig.~\ref{fig: backoff_policy}, we consider the GBA protocol that works as follows.
\begin{itemize}
    \item When a user completes a transmission, regardless of whether the transmission is successful, it independently draws a backoff counter value $H = h$ according to its PMF $(f_h)_{h \in \mathbb{N}_0}$. 
    If $h \geq 1$, the user remains silent for $h$ consecutive slots, represented by the states $\mathrm{BACKOFF}(h), \ldots, \mathrm{BACKOFF}(1)$, and then enters the $\mathrm{READY}$ state; otherwise, the user immediately enters the $\mathrm{READY}$ state.
    \item In the $\mathrm{READY}$ state, the user independently attempts to transmit at the beginning of each slot with a constant probability $p \in (0, 1)$. 
    If it does not transmit, it stays in the $\mathrm{READY}$ state and independently retries with probability $p$ in the next slot. 

\end{itemize}

The GBA protocol can include existing feedback-free schemes in the AoI literature~\cite{Yates2017ISIT, Buratto2025CL, Ngo2025Tcom, Fantcom2025} as particular cases: setting $f_0 = 1$ (i.e., no backoff) yields the conventional slotted ALOHA~\cite{Yates2017ISIT}, setting $f_{h_0} = 1$ for a fixed $h_0 \ge 1$ (i.e., deterministic backoff) yields the WaG~\cite{Fantcom2025}, and setting $f_h = (1 - \eta)\eta^{h-1}$, $h \ge 1$ with $\eta \in (0, 1)$ (i.e., geometric backoff) yields the protocols in~\cite{Buratto2025CL, Fantcom2025, Ngo2025Tcom}.
Beyond these, the GBA accommodates other popular backoff distributions, such as discrete uniform~\cite{Hu2022TWC} and truncated geometric~\cite{Cordeschi2024ToN} distributions.

All the users employ the same backoff distribution $(f_h)_{h \in \mathbb{N}_0}$ and the same transmission probability $p$, and hence are statistically identical.
Thus, the AAoI of the network is equal to the AAoI of an arbitrary tagged user, i.e.,
\( 
{\Delta} = {\Delta_n},
\forall n\in\mathcal{N}.
\)
Hence, it suffices to focus on an arbitrary tagged user and drop the user index in the following analyses.

\section{Markovian Analysis and AAoI Decomposition of the GBA}
\label{Sec: Markovian Modeling and AoI Decomposition}

In this section, we establish the theoretical preliminaries for the exact and asymptotic AAoI analyses of the GBA presented in subsequent sections.
We first characterize the access dynamics under the GBA through Markovian modeling. 
Based on such modeling, we then derive a decomposition of the AAoI by exploiting the renewal structure and stationarity property of the system.

\subsection{Markovian Modeling}
\label{Sec: Markovmodeling}

As described in Section~\ref{sec: protocol design}, under the GBA, the tagged user's access state process evolves independently of other users, 
but its transmission outcomes depend on the simultaneous transmission actions of the remaining users.
Accordingly, we characterize the transmission behavior of the tagged user through a one-dimensional discrete-time Markov chain (DTMC), and then characterize the aggregate access-state process of the remaining users through a multi-dimensional DTMC.

Define the state process
\(\bm X \triangleq (X_t)_{t \in \mathbb{N}_0} \),
where
\( 
X_t \in \mathbb{N}_0 
\)
denotes the tagged user's access state in slot $t$.
Here, $X_t = 0$ indicates the $\mathrm{READY}$ state, while
$X_t = x \in \mathbb{Z^+}$ indicates that the tagged user has $x$ remaining backoff slots before returning to the $\mathrm{READY}$ state.
For each $x, x' \in \mathbb{N}_0$, the state transition probabilities of $\bm X$ are given by
\begin{align}
P^{\bm X}_{x, x'} &\triangleq \Pr(X_{t+1} = x' \mid X_t = x)
=
\begin{cases}
1,            & \text{if } x \in \mathbb{Z^+}, \; x' = x - 1, \\
1 - p + pf_0, & \text{if } x = 0,\;x' = 0, \\
pf_{x'},      & \text{if }x = 0, \; x' \in \mathbb{Z^+}, \\
0,            & \text{otherwise}.
\end{cases}
\label{eq:Xtransition_random}
\end{align}
Let
\(
\mathbf P^{\bm X} \triangleq
(P^{\bm X}_{x, x'})_{x, x' \in \mathbb{N}_0}
\)
denote the transition matrix of $\bm X$.
Note that every state reaches the $\mathrm{READY}$ state in a finite number of steps, and every state accessible from the $\mathrm{READY}$ state communicates with it.
Moreover, since $p\in(0,1)$, the $\mathrm{READY}$ state possesses a self-loop, making its communicating class aperiodic.
Every $\mathrm{BACKOFF}$ state reaches $\mathrm{READY}$ in finitely many steps, so this class is the unique closed communicating class.
The expected return time to $\mathrm{READY}$ is $1 + p\mathbb E[H]<\infty$, since $\mathbb E[H] < \infty$.
Hence, the class is positive recurrent, and the chain admits a unique stationary distribution~\cite[Thm.~1.7.7]{Norris1997},
\(
\bm\pi^{\bm X} \triangleq
( \pi_x^{\bm X} )_{x\in\mathbb{N}_0}
\).
Solving the balance equations
\(
\bm\pi^{\bm X} \mathbf P^{\bm X} = \bm\pi^{\bm X}
\)
and
\(
\sum_{x \in \mathbb{N}_0} \pi_x^{\bm X} = 1
\)
yields
\begin{align}
\pi_x^{\bm X} =
\begin{cases}
\displaystyle
\frac{1}{1 + p \mathbb E[H] },
& \text{if }x = 0\, , \\
\displaystyle
\frac{ p \sum_{h = x }^{ \infty } f_h } { 1 + p \mathbb E[H] },
& \text{if }x \in \mathbb{Z^+}\, .
\end{cases}
\label{eq:pi_X_random}
\end{align}

Define the state process
\(
\bm Y  \triangleq
\Big( \bm Y_t \triangleq (Y_{x, t})_{ x \in \mathbb{N}_0 }
\Big)_{t \in \mathbb{N}_0},
\)
where $Y_{x,t}$ denotes the number of the remaining users (not including the tagged user) in state $x\in\mathbb{N}_0$.
Let
\begin{align}
\mathcal Y \triangleq
\big\{ (y_x)_{ x \in \mathbb{N}_0 }: \; y_x \in \{0, 1, \ldots, N - 1\},
\; x \in \mathbb{N}_0, \sum\nolimits_{x \in \mathbb{N}_0} y_x = N - 1
\big\}
\end{align}
denote the state space of $\bm Y$.
Under the GBA, $\bm Y$ is formed by the composition of $N-1$ independent DTMCs, each being identical to $\bm X$.
For each $\bm y, \bm y' \in \mathcal Y$, the state transition probabilities of $\bm Y$ can be obtained as
\begin{align}
P^{\bm Y}_{\bm y, \bm y'}
\triangleq
\Pr( \bm Y_{t+1} = \bm y' \mid \bm Y_t = \bm y )
& = \sum_{ (u_{j,k})_{j,k\in\mathbb{N}_0} \in \mathcal U_{\bm y,\bm y'} }
\Big( \prod_{j,k\in\mathbb{N}_0} \left( P^{\bm X}_{j,k}
\right)^{u_{j,k}} \Big) \prod_{j\in\mathbb{N}_0}
\frac{ y_j! }{ \prod_{k\in\mathbb{N}_0}u_{j,k}! } \, ,
\label{eq:Ytransition_random}
\end{align}
where $u_{j,k}$ denotes the number of users (not including the tagged user) moving from state $j$ to state $k$, and
\begin{align}
\mathcal U_{\bm y, \bm y'}  \triangleq
\Big\{ (u_{j, k})_{j, k \in \mathbb{N}_0}:
&
\sum\nolimits_{k \in \mathbb{N}_0} u_{j,k} = y_j,
\forall j \in \mathbb{N}_0,
\sum\nolimits_{j \in \mathbb{N}_0} u_{j,k} = y'_k,
\forall k \in \mathbb{N}_0
\Big\}.
\end{align}
In~\eqref{eq:Ytransition_random}, the multinomial coefficient
\(
y_j!/\prod_{k\in\mathbb{N}_0} u_{j,k}!
\)
counts the number of ways to partition the $y_j$ distinguishable users into groups of sizes $(u_{j,k})_{k\in\mathbb{N}_0}$, while
\(
\prod_{k\in\mathbb{N}_0} ( P^{\bm X}_{j,k} )^{u_{j,k}}
\)
gives the probability of a specific such partition.
Since the total number of the remaining users is finite, each feasible transition array $(u_{j,k})_{j,k\in\mathbb N_0}$ has only finitely many nonzero entries.
Hence, the products in~\eqref{eq:Ytransition_random} are well-defined.
Since the $N-1$ users evolve independently according to the same aperiodic Markov chain $\bm X$, which admits a unique stationary distribution, the aggregate process $\bm Y$ also admits a unique stationary distribution
\(
\bm\pi^{\bm Y} \triangleq
\left( \pi_{\bm y}^{\bm Y} \right)_{\bm y\in\mathcal Y}
\),
which is given by the multinomial form
\begin{align}
\pi_{\bm y}^{\bm Y}
= \frac{ (N-1)! } { \prod_{x\in\mathbb{N}_0} y_x! }
\prod_{x\in\mathbb{N}_0}
\left( \pi_x^{\bm X} \right)^{y_x}, \quad \bm y\in\mathcal Y.
\label{eq:pi_Y_random}
\end{align}

\begin{remark}
Note that the above characterization of $\bm Y$ applies more generally to aggregate access-state Markov chains that track the numbers of homogeneous users in different states~\cite{Ngo2025Tcom}, provided that the individual state processes evolve independently according to an identical transition matrix and admit a unique stationary distribution. 
\end{remark}

\subsection{AAoI Decomposition}
\label{sec: Decomposition of Average AoI}

We first decompose the cumulative AoI into the AoI areas accumulated over consecutive inter-transmission intervals using the geometrical analysis, which is applicable to arbitrary access policies.
Over a finite time horizon $[0, T - 1]$, consider those sample paths associated with the GBA, where a total of $U(T)$ transmissions of the tagged user are conducted at slots
\( \ell_1, \ell_2, \ldots, \ell_{U(T)}. \)
Let
\(
L_k \triangleq \ell_k - \ell_{k - 1}
\)
denote the $k^{\mathrm{th}}$ inter-transmission interval, with
$\ell_0 = -1$ and $\ell_{U(T) + 1} = T - 1$, for $k=1, 2, \ldots, U(T) + 1$.
Define $R(T)$ as the cumulative AoI of the tagged user over $[0, T - 1]$.
Then, following~\cite{Zhu2026tcom, Munari2025TCOM}, the conditional time-average expected AoI over $[0, T - 1]$ given
$\{\ell_k\}_{k = 1}^{U(T)}$ is
\begin{align}
\frac { \mathbb E \left[ R(T) \middle| \{\ell_k\}_{k = 1}^{U(T)} \right] } {T}
= \frac{1}{T}{ \sum_{k = 1}^{U(T)+1} L_k
\left[ \frac{L_k+1}{2} + \sum_{k' = 1}^{k-1} L_{k'}\phi_{k,k'} \right] },
\label{eq:aoi_decomposition_failure_random}
\end{align}
where the expectation is taken with respect to the randomness of the transmission outcomes conditioned on the given transmission instants $\{\ell_k\}_{k = 1}^{U(T)}$,
and \( L_k (L_k + 1) / 2 \) accounts for the growth of AoI during the $k^{\mathrm{th}}$ inter-transmission interval of length $L_k$, whereas $L_k L_{k'}$ captures a rectangle of sides $L_k$ and $L_{k'}$ representing the additional AoI due to a sequence of consecutive failures spanning from the $k'^{\mathrm{th}}$ to the $(k-1)^{\mathrm{th}}$ transmission, weighted by the probability
\begin{align}
\phi_{k,k'} 
& \triangleq \Pr \big( S_{\ell_{k'}} = S_{\ell_{k'+1}} = \cdots =
S_{\ell_{k-1}} = 0 | \{\ell_k\}_{k = 1}^{U(T)} \big).
\label{eq:phi_k_k_random} 
\end{align}

Based on~\eqref{eq:aoi_decomposition_failure_random}, we derive the following inter-transmission-based AAoI decomposition under the GBA, by exploiting the renewal structure of the tagged user's transmission process $\bm X$ and the stationarity of the remaining users' aggregate access-state process $\bm Y$
(see Section~\ref{Sec: Markovmodeling}).

\begin{theorem}
\label{thm: decomposition of AoI}
Under the GBA, the AAoI in finite-$N$ networks is given by
\begin{align}
\Delta_\mathrm{GBA}
= \frac{ \mathbb E[L^2] } { 2\mathbb E[L] } + \frac{1}{2}
+ \mathbb E[L] \sum_{m=1}^{\infty}  \Phi_m,
\label{eq:aoi_failure_expectation_random}
\end{align}
where $L$ denotes a generic inter-transmission interval of the tagged user and $\Phi_m$ denotes the probability that the tagged user experiences $m$ generic consecutive failures in the stationary regime, i.e., 
\begin{align}
    \Phi_m \triangleq
     \Pr \left( S_{\ell_{k_0}} = \cdots = S_{\ell_{k_0+m-1}} = 0 \right),
    \label{eq:phim_random}
\end{align}
where $\ell_{k_0},\ldots,\ell_{k_0+m-1}$ are arbitrary $m$ consecutive transmission instants of the tagged user in the stationary regime.
Moreover, we have
\begin{equation}
    \Delta_\mathrm{GBA} < \infty.
\end{equation}

\end{theorem}

\begin{proof}

Rearranging the terms in~\eqref{eq:aoi_decomposition_failure_random} and using the law of total expectation yields
\begin{align}
\frac{ \mathbb E \left[ R(T) \right] }{T}
= \; & \frac{1}{T} \mathbb E \left[ \sum_{k = 1}^{U(T)+1} \frac{L_k(L_k+1)}{2} \right]
+ \frac{1}{T} \mathbb E \left[ \sum_{m=1}^{U(T)} \sum_{k=m+1}^{U(T)+1} L_k L_{k-m} \phi_{k, k-m} \right],
\label{eq:finiteT_expected_aoi_random}
\end{align}
where the expectation is taken with respect to the randomness of the transmission instants $\{\ell_k\}_{k = 1}^{U(T)}$.
Under the GBA, the inter-transmission intervals $\{L_k\}_{k = 1}^{U(T)}$ of the tagged user form an i.i.d. renewal sequence, where a generic inter-transmission interval can be written as
\(
L = H + G
\),
with \(G\) denoting the number of slots spent in the $\mathrm{READY}$ state until the next transmission.
Since all positive integer-order moments of $H$ are finite by assumption in Section~\ref{sec: protocol design} and $G$ is geometrically distributed with $p \in (0, 1)$, all positive integer-order moments of $L = H + G$ are also finite, i.e., 
\begin{equation}\label{eq:momentL}
    \mathbb E[L^r]<\infty, \quad \forall r\in\mathbb{Z}^+.
\end{equation}

By the expected-value form of the renewal-reward theorem~\cite[Thm.~2.1]{Sigman2009Renewal}, we obtain the first term in~\eqref{eq:finiteT_expected_aoi_random} except the contribution of the final interval $L_{U(T) + 1}$ as
\begin{align}
\lim_{T\to\infty}\frac{1}{T}
\mathbb E\left[\sum_{k=1}^{U(T)} \frac{L_k(L_k+1)}{2} \right]
= \frac{\mathbb E[L(L+1)/2]} {\mathbb E[L]}.
\label{eq: EL_theorem}
\end{align}

Next, we analyze the second term in~\eqref{eq:finiteT_expected_aoi_random}, excluding the contribution of the final interval $L_{U(T) + 1}$.
For each $m \geq 1$ and $k \geq m + 1$, define
\begin{equation}
    Z_{k,m} \triangleq L_k L_{k-m} \phi_{k, k-m}.
\end{equation}
We establish the following properties in the stationary regime.
\begin{enumerate}[label=(\roman*)]

    \item
    Under the GBA, $\bm Y$ is independent of the tagged user's access process and is stationary (see Section~\ref{Sec: Markovmodeling}).
    Hence, the joint distribution of $\{\bm Y_{\ell_j}\}_{j=k-m}^{k-1}$ depends on $\{\ell_j\}_{j=k-m}^{k-1}$ only through their relative spacings $\{L_j\}_{j = k - m + 1}^{k - 1}$.

    \item
    By property (i) and~\eqref{eq:phim_random}, $\phi_{k,k-m}$ depends on $\{\ell_j\}_{j=k-m}^{k-1}$ only through $\{L_j\}_{j = k - m + 1}^{k - 1}$.
    Meanwhile, $\{L_j\}_{j = k - m}^{k}$ are distinct renewal intervals.
    Thus, the three random variables
    \(
    L_k, \, L_{k-m}, \)
    \(
    \phi_{k,k-m}
    \)
    are mutually independent.

    \item
    By property (ii), $Z_{k,m}$ depends on $\{\ell_j\}_{j = k - m-1}^{k}$ only through their relative spacings $\{L_j\}_{j = k - m}^{k}$.
    By the renewal property of $\{L_j\}_{j = k - m}^{k}$, the joint distribution of \( \{L_j\}_{j = k - m}^{k} \) does not depend on $k$ and is hence invariant under shifts of $k$.
    Therefore, for each fixed $m$, both \( \left( \phi_{k,k-m} \right)_{k \geq m + 1} \) and \( \left( Z_{k,m} \right)_{k \geq m + 1} \) are stationary sequences.

    \item
    By property~(iii), any two distinct subsequences of $(Z_{k,m})_{k \geq m + 1}$, whose indices are separated by more than $m$, depend on disjoint groups of i.i.d. renewal intervals, respectively, and are thus mutually independent. 
    So, the sequence is $m$-dependent and hence strongly mixing~\cite[Sec.~2.1]{Bradley2005}. 
    Together with the stationarity established in property~(iii), this further implies the ergodicity of the sequence.

    \item
    For each fixed $m\geq 1$ and $k \geq m + 1$, since $0\leq\phi_{k,k-m}\leq 1$ and $\mathbb E[L^2]<\infty$ by~\eqref{eq:momentL}, we have $\mathbb E[|Z_{k,m}|]<\infty$, establishing the integrability of $Z_{k,m}$.

\end{enumerate}

Combining the above properties with the ergodic theorem~\cite[Thm.~6.2.1]{Durrett2019} and the fact that $U(T)\to\infty$ almost surely as $T\to\infty$, for each $m \ge 1$, we have
\begin{align}
\lim_{T \to \infty} \frac{1}{U(T)}\sum_{k = m + 1}^{U(T)} Z_{k, m} = \mathbb E[ Z_{k,m} ] = (\mathbb E[L])^2\Phi_m, \qquad  \text{ a.s. } 
\label{eq: ZU}
\end{align}
Furthermore, using the elementary renewal theorem~\cite[Thm.~1.1]{Sigman2009Renewal} gives
\begin{align}
\lim_{T \to \infty} \frac{U(T)}{T}
= \frac{1}{\mathbb E[L]}, \qquad  \text{ a.s. }
\label{eq: UT}
\end{align}
Combining~\eqref{eq: ZU} and~\eqref{eq: UT} gives
\begin{align}
\lim_{T \to \infty} \frac{1}{T}\sum_{k = m + 1}^{U(T)} Z_{k,m}
= \mathbb E[L] \Phi_m, \qquad  \text{ a.s. }
\label{eq: ZTEL}
\end{align}
Using $0 \leq \phi_{k,k-m} \leq 1$, $2L_kL_{k-m} \leq L_k^2 + L_{k-m}^2$ and $U(T) \leq T$, we have
\begin{align}
0 \leq \frac 1 T \sum_{k = m + 1}^{U(T)} Z_{k,m}
\leq \frac 1 T \sum_{k = m + 1}^{U(T)} \frac{L_k^2 + L_{k-m}^2}{2}
\leq\frac1T\sum_{j = 1}^{T} L_j^2.
\end{align}
Hence, by Jensen's inequality and~\eqref{eq:momentL}, we have
\begin{align}
&\sup_{T \geq 1}
\mathbb E\left[ \left(\frac1T\sum_{k=m+1}^{U(T)}Z_{k,m}\right)^2 \right]
\leq \sup_{T \geq 1} \mathbb E\left[ \frac1T\sum_{j=1}^{T}L_j^4 \right]
= \mathbb E[L^4] 
< \infty.
\label{eq: uniforminterg}
\end{align}
Thus, for each $m \geq 1$, the sequence $\left\{\frac{1}{T}\sum_{k=m+1}^{U(T)}Z_{k,m}\right\}_{T \geq 1}$ is uniformly integrable~\cite[Thm.~4.6.2]{Durrett2019}.
Combining this with the almost sure convergence in~\eqref{eq: ZTEL} and applying the Vitali Convergence Theorem~\cite[Thm.~4.6.3]{Durrett2019} yields
\begin{align}
\lim_{T \to \infty}
\mathbb E\left[ \frac1T\sum_{k=m+1}^{U(T)} Z_{k,m} \right]
=\mathbb E[L]\Phi_m.
\label{eq:term_second_phi_random}
\end{align}
Since
$\phi_{k,k-m}\leq(1-\delta)^m$,
where
$\delta\triangleq(1-\varepsilon)(1-p)^{N-1}>0$,
and $2L_kL_{k-m}\leq L_k^2+L_{k-m}^2$,
we have
\begin{align}
 \mathbb E\left[ \frac{1}{T} \sum_{k=m+1}^{U(T)}Z_{k,m} \right]
\leq (1 - \delta)^m
\mathbb E\left[ \frac{1}{T} \sum_{j=1}^{U(T)}L_j^2 \right]
\leq \mathbb E[L^2](1-\delta)^m, 
\label{eq:second_term_dominating_bound_random}
\end{align}
for any $T, m \ge 1$.
Here, the second inequality follows from $U(T) \leq T$.
By~\eqref{eq:momentL}, we have
\begin{align}
\sum_{m=1}^{\infty} \mathbb E[L^2](1-\delta)^m
=  \mathbb E[L^2](1-\delta)/\delta
< \infty.
\end{align}
Using the dominated convergence theorem~\cite[Thm.~1.5.8]{Durrett2019} together with~\eqref{eq:term_second_phi_random} yields
\begin{align}
\lim_{T\to\infty} \sum_{m=1}^{\infty} \mathbb E\left[ \frac{1}{T} \sum_{k=m+1}^{U(T)}Z_{k,m} \right]
= \sum_{m=1}^{\infty} \lim_{T\to\infty} \mathbb E\left[ \frac{1}{T} \sum_{k=m+1}^{U(T)}Z_{k,m} \right]
= \mathbb E[L]\sum_{m=1}^{\infty}\Phi_m.
\label{eq:second_term_limit_random}
\end{align}

We next show that the contributions of the final interval $L_{U(T) + 1}$ to both terms of~\eqref{eq:finiteT_expected_aoi_random} vanish as $T \to \infty$.
Combining the Cauchy--Schwarz inequality, the inequality $L_{U(T)+1}^4\leq\sum_{j=1}^{T+1}L_j^4$ and~\eqref{eq:momentL}, we have
\begin{align}
\frac{\mathbb E[L_{U(T)+1}(L_{U(T)+1} + 1)]}{2T}
\leq \frac{\mathbb E[L_{U(T)+1}^2]}{T}
\leq
\frac{\sqrt{\mathbb E[L_{U(T)+1}^4]}}{T}
\leq
\frac{\sqrt{(T+1)\mathbb E[L^4]}}{T}
\longrightarrow0,
\label{eq:boundary_bound_random}
\end{align}
as $T \to \infty$.
Similarly, for each $m \geq 1$, since $0 \leq \phi_{k,k-m} \leq 1$, we have
\begin{align}
Z_{U(T)+1,m}
\leq L_{U(T)+1}L_{U(T)+1-m}
\leq \frac{L_{U(T)+1}^2 + L_{U(T)+1-m}^2}{2}
\leq \sqrt{\sum_{j=1}^{T+1}L_j^4}.
\end{align}
Consequently, by the Cauchy--Schwarz inequality and~\eqref{eq:momentL}, we have
\begin{align}
\frac{\mathbb E[ Z_{U(T)+1,m} ]}{T}
\leq
\frac{1}{T} \mathbb E\left[ \sqrt{\sum_{j=1}^{T+1}L_j^4} \right]
\leq \frac{\sqrt{(T+1)\mathbb E[L^4]}}{T}
\longrightarrow 0,
\label{eq: lastZUT}
\end{align}
as $T \to \infty$.

Finally, substituting~\eqref{eq: EL_theorem},~\eqref{eq:second_term_limit_random},~\eqref{eq:boundary_bound_random} and~\eqref{eq: lastZUT} into~\eqref{eq:finiteT_expected_aoi_random} yields~\eqref{eq:aoi_failure_expectation_random}.

Moreover, we have
\begin{align}
    \sum_{m = 1}^{\infty} \Phi_m 
    \leq \sum_{m = 1}^{\infty} (1 - \delta)^m 
    = \frac{1 - \delta}{\delta} < \infty.
\end{align}
Together with $1 \leq \mathbb E [L] \leq \mathbb E[L^2] < \infty$ by~\eqref{eq:momentL}, we have $\Delta_\mathrm{GBA} < \infty$ in~\eqref{eq:aoi_failure_expectation_random}.
\end{proof}

\begin{remark}

In conventional AoI analyses~\cite{Munari2022GLOBECOM, Buratto2025CL, Ngo2025Tcom, Fantcom2025}, the AAoI is often expressed in terms of the first and second moments of the inter-successful-transmission interval of a generic user.
In contrast, as shown in~\eqref{eq:aoi_failure_expectation_random}, we decompose the AAoI in terms of the first and second moments of the tagged user's inter-transmission interval and the consecutive-failure probabilities.
This decomposition exploits several structural properties specific to the GBA. 
Specifically, the i.i.d. inter-transmission intervals allow the tagged user's transmission timing to be treated separately, while the temporal dependence of its transmission outcomes across transmission instants is captured through the consecutive-failure probabilities induced by the access-state evolution of the remaining users.
Consequently, in contrast to~\cite{Ngo2025Tcom}, this decomposition does not require jointly tracking the state of the tagged user and the aggregate access-state of the remaining users. 
As we will show in Sections~\ref{sec: Exact AoI Analysis}--\ref{sec: Asymptotic AoI Analysis}, this not only helps reduce the complexity of the exact AAoI analysis, but also offers a more tractable structural basis that facilitates the asymptotic AAoI analysis.

\end{remark}

\section{Exact AAoI Analysis of the GBA}
\label{sec: Exact AoI Analysis}

Building upon the Markovian modeling and the AAoI decomposition developed in Section~\ref{Sec: Markovian Modeling and AoI Decomposition}, we establish a closed-form expression for the exact AAoI of the GBA in finite-$N$ networks.

\begin{theorem}
\label{thm:exact_expression_random}

Under the GBA, the exact AAoI in finite-$N$ networks can be computed by
\begin{align}
{\Delta_\mathrm{GBA}}
=\; &
\frac{ \mathbb E[H^2] + \frac{2\mathbb E[H]}{p} + \frac{2-p}{p^2} } 
{ 2 \Big( \mathbb E[H]+\frac{1}{p} \Big) }
+ \frac{1}{2} + { \Big( \mathbb E[H]+\frac{1}{p} \Big) \bm\pi^{\bm Y} \left( \mathbf I - \mathbf F \mathbf J \right)^{-1} \mathbf F \mathbf 1 }, 
\label{eq:exact_aoi_random}
\end{align}
where
\begin{align}
\mathbf F & = \mathbf P^{\bm Y} - (1 - \varepsilon) \mathbf P^{\bm Y,0}\, , 
\label{eq:F} \\
P^{\bm Y,0}_{\bm y,\bm y'}
&= (1-p)^{y_0}
\mathbbm 1_{\left\{
y'_0=y_0+y_1,\;
y'_x=y_{x+1},\ \forall x\in\mathbb Z^+
\right\}},
\quad \bm y,\bm y'\in\mathcal Y\, ,
\label{eq:PY0_definition_random} \\
\mathbf  J
& = p \Big( \sum_{h \in \mathbb{N}_0} f_h (\mathbf P^{\bm Y})^h \Big) \left[ \mathbf I - (1-p)\mathbf P^{\bm Y} \right]^{-1}.
\label{eq:Gamma_theorem_random} 
\end{align}

\end{theorem}

\begin{proof}

Recall that $G$ denotes the number of slots spent in the $\mathrm{READY}$ state until the next transmission, which follows a geometric distribution, i.e.,
\(
\Pr(G = g) = p(1-p)^{g-1}, g \geq 1.
\)
Since the backoff duration $H$ is independent of the subsequent $\mathrm{READY}$ duration $G$, we obtain
\begin{align}
\mathbb E[L] 
& = \mathbb E[H] + \frac{1}{p},  \label{eq:EL_random} \\
\mathbb E[L^2] 
& = \mathbb E[H^2] + \frac{2\mathbb E[H]}{p} + \frac{2-p}{p^2}.
\label{eq:EL2_random}
\end{align}

Next, we derive the consecutive-failure probabilities $\{\Phi_m\}_{m \geq 1}$ based on the aggregate access-state process $\bm Y$.
Without loss of generality, we focus on a sequence of $m$ consecutive transmission instants of the tagged user in the stationary regime, i.e.,
\(
\{ \ell_k \}_{k = k_0}^{k_0 + m - 1}.
\)

Let
\(
\bm y_{\ell_k} \triangleq (y_{x,\ell_k})_{x\in\mathbb N_0}
\)
denote the aggregate access-state observed at the transmission instant $\ell_k$, for each $k \in \{k_0, \ldots, k_0 + m - 1\}$.
By the law of total probability, from~\eqref{eq:phim_random}, we have
\begin{align}
\Phi_m 
= \sum_{ \bm y_{\ell_{k_0} }, \ldots, \bm y_{\ell_{k_0 + m - 1} } \in \mathcal Y }
 \Pr( \bm Y_{\ell_{k_0}} = \bm y_{\ell_{k_0}} ) \Pr \big( S_{\ell_{k_0 + m - 1} }=0 | \bm Y_{\ell_{k_0 + m - 1} } = \bm y_{\ell_{k_0 + m -1} } \big)
  \notag \\
\times \prod_{k = k_0 }^{k_0 + m - 2} \Pr \left( S_{\ell_k}=0, \bm Y_{\ell_{k+1}} = \bm y_{\ell_{k+1}} \middle| \bm Y_{\ell_k} = \bm y_{\ell_k} \right),
\label{eq:phi_m_probability_expansion_random}
\end{align}
where 
\(
\Pr( \bm Y_{\ell_{k_0}}=\bm y_{\ell_{k_0}} )
= \pi_{\bm y_{\ell_{k_0}}}^{\bm Y}
\)
since $\bm Y$ is stationary and is independent of the transmission process of the tagged user.

To evaluate~\eqref{eq:phi_m_probability_expansion_random}, we derive the following two quantities. 
The first is
\begin{align}
F_{\bm y_{\ell_k}, \, \bm y }
& \triangleq \Pr
\Big( S_{\ell_k} = 0, \bm Y_{\ell_k+1} = \bm y
| \bm Y_{\ell_k} = \bm y_{\ell_k} \Big) \notag \\
& =
\Pr \Big( \bm Y_{\ell_k+1} = \bm y, \sum_{n' \neq n} D_{n', \ell_k} > 0 | \bm Y_{\ell_k} = \bm y_{\ell_k} \Big)
+
\varepsilon \Pr \Big( \bm Y_{\ell_k+1} = \bm y, \sum_{n' \neq n} D_{n', \ell_k} = 0 | \bm Y_{\ell_k} = \bm y_{\ell_k} \Big) \notag\\
& =
\Pr \left( \bm Y_{\ell_k+1} = \bm y \middle| \bm Y_{\ell_k} = \bm y_{\ell_k} \right) 
- (1 - \varepsilon) \Pr \Big( \bm Y_{\ell_k+1} = \bm y, \sum_{n' \neq n} D_{n', \ell_k} = 0 | \bm Y_{\ell_k} = \bm y_{\ell_k} \Big) \notag\\
&= P^{\bm Y}_{\bm y_{\ell_k},\,\bm y}
- (1-\varepsilon)(1-p)^{y_{0,\ell_k}}
\mathbbm 1_{\left\{
y_0=y_{0,\ell_k}+y_{1,\ell_k},\;
y_x=y_{x+1,\ell_k},\
\forall x\in\mathbb Z^+
\right\}},
\label{eq:failure_marked_kernel_random}
\end{align}
where \(\bm y = (y_x)_{x \in \mathbb N_0}\) denotes the aggregate access-state at the instant $\ell_k + 1$, and $n, n'$ denote the indices of the tagged user and non-tagged user, respectively.
This is because an arbitrary transmission of the tagged user fails at instant $\ell_k$ in either of the following two mutually exclusive cases:
(i) at least one non-tagged user transmits, i.e., $\sum_{n' \neq n} D_{n', \ell_k} > 0$;
or (ii) no non-tagged user transmits, i.e., $\sum_{n' \neq n} D_{n', \ell_k} = 0$, but the transmission is unsuccessful due to the channel error, which occurs with probability $\varepsilon$.
The second is
\begin{align}
 J_{\bm y,\bm y_{\ell_{k+1}}}
&\triangleq
\Pr \left( \bm Y_{\ell_{k+1}} = \bm y_{\ell_{k+1}}
\middle| \bm Y_{\ell_k+1} = \bm y \right) \notag \\
& = \sum_{h \in \mathbb{N}_0} \sum_{g=1}^{\infty}
\Pr( H = h ) \Pr( G = g ) 
\Pr \left( \bm Y_{\ell_{k + 1}} = \bm y_{\ell_{k + 1}}
\middle| \bm Y_{\ell_k + 1} = \bm y,
H = h, G = g \right). \notag \\
&=\sum_{h \in \mathbb{N}_0} \sum_{g=1}^{\infty}
f_h p (1 - p)^{g - 1} \left[ (\mathbf P^{\bm Y})^{h + g - 1} \right]_{\bm y, \bm y_{\ell_{k + 1}}},
\label{eq:embedded_gap_kernel_expand_random}
\end{align}
where $\left[(\mathbf P^{\bm Y})^{h+g-1}\right]_{\bm y,\bm y_{\ell_{k+1}}}$ denotes the $(\bm y,\bm y_{\ell_{k+1}})$-entry of $(\mathbf P^{\bm Y})^{h+g-1}$.
This is because, conditioned on $H = h$ and $G = g$, considering that the state $\bm Y_{\ell_k+1}$ has already incorporated the transition occurring in the current tagged-transmission instant $\ell_k$, the aggregate process undergoes exactly
\(
h + g - 1
\)
transitions from instant $\ell_k+1$ to instant $\ell_{k+1}$.

By~\eqref{eq:failure_marked_kernel_random} and~\eqref{eq:embedded_gap_kernel_expand_random}, we have
\begin{align}
\Pr \left( S_{\ell_k} = 0, \bm Y_{\ell_{k+1}} = \bm y_{\ell_{k+1}}
\middle| \bm Y_{\ell_k} = \bm y_{\ell_k} \right)
& = \sum_{\bm y \in \mathcal Y} F_{\bm y_{\ell_k}, \bm y}
 J_{\bm y, \bm y_{\ell_{k+1}}}, 
\label{eq:FG_transition_random}  \\
\Pr \left( S_{\ell_{k_0 + m - 1}} = 0 \middle| \bm Y_{\ell_{k_0 + m - 1}} = \bm y_{\ell_{k_0 + m - 1}} \right)
& = \sum_{\bm y \in \mathcal Y} F_{\bm y_{\ell_{k_0 + m - 1}}, \bm y}.
\label{eq:F1_random}
\end{align}
Substituting~\eqref{eq:FG_transition_random} and~\eqref{eq:F1_random} into~\eqref{eq:phi_m_probability_expansion_random}, for each $m \geq 1$, we obtain
\begin{align}
\Phi_m = \bm\pi^{\bm Y} ( \mathbf F \mathbf  J )^{m-1} \mathbf F \mathbf 1, 
\label{eq:exact_Pm_random}
\end{align}
where $\mathbf F$ is given by~\eqref{eq:F}--\eqref{eq:PY0_definition_random} due to~\eqref{eq:failure_marked_kernel_random}, and $\mathbf J$ can be obtained by~\eqref{eq:embedded_gap_kernel_expand_random} and is given by
\begin{align}
\mathbf  J
= p \Big( \sum_{h \in \mathbb{N}_0} f_h (\mathbf P^{\bm Y})^h
\Big) \left[ \sum_{g=0}^{\infty}
\left( (1-p)\mathbf P^{\bm Y} \right)^g \right] .
\label{eq:embedded_gap_kernel_series_random}
\end{align}
Since $\mathcal Y$ is countably infinite, we interpret $\mathbf P^{\bm Y}$ as a bounded linear operator on $\ell^\infty(\mathcal Y)$
\footnote{$\ell^\infty(\mathcal Y) \triangleq \{\bm v:\mathcal Y \to \mathbb R \mid \sup_{\bm y\in\mathcal Y}|v_{\bm y}|<\infty\}$ denotes the Banach space of bounded real-valued functions on $\mathcal Y$, equipped with the norm $\|\bm v\|_\infty\triangleq \sup_{\bm y\in\mathcal Y}|v_{\bm y}|$.
For a bounded matrix operator $\mathbf A$, its induced
operator norm is $\|\mathbf A\|_\infty \triangleq
\sup_{\|\bm v\|_\infty\leq1}\|\mathbf A\bm v\|_\infty
=\sup_{\bm y\in\mathcal Y} \sum_{\bm y'\in\mathcal Y}|a_{\bm y,\bm y'}|$~\cite[Prop.~3.1]{Boukas2017Infinite}.}.
Combining $\|\mathbf P^{\bm Y}\|_\infty=1$, $p\in(0,1)$, and $\sum_{h\in\mathbb N_0}f_h=1$, we conclude that both $\sum_{h\in\mathbb N_0}f_h(\mathbf P^{\bm Y})^h$ and $\sum_{g=0}^{\infty}((1-p)\mathbf P^{\bm Y})^g$ converge in operator norm.
Hence, by the Neumann series theorem~\cite[Thm.~10]{Ozdemir2013},
$\mathbf I-(1-p)\mathbf P^{\bm Y}$ admits a bounded inverse on $\ell^\infty(\mathcal Y)$, given by
\(
\left[\mathbf I-(1-p)\mathbf P^{\bm Y}\right]^{-1}
= \sum_{g=0}^{\infty} \left((1-p)\mathbf P^{\bm Y}\right)^g
\).
Consequently, $\mathbf J$ in~\eqref{eq:embedded_gap_kernel_series_random} is well defined and can be obtained as
\begin{align}
\mathbf J
= p\left( \sum_{h\in\mathbb N_0} f_h(\mathbf P^{\bm Y})^h \right)
\left[ \mathbf I-(1-p)\mathbf P^{\bm Y} \right]^{-1}.
\label{eq:embedded_gap_kernel1_random}
\end{align}
Since $\mathbf J$ is a stochastic matrix, $\mathbf J \mathbf 1 = \mathbf 1$.
Moreover, by the definition of $\mathbf F$,
\begin{align}
(\mathbf F\mathbf 1)_{\bm y}
=1-(1-\varepsilon)(1-p)^{y_0}
\leq 1-\delta,
\end{align}
where $\delta=(1-\varepsilon)(1-p)^{N-1}>0$.
Since $\mathbf F\mathbf J$ is nonnegative,
\begin{align}
\|\mathbf F\mathbf J\|_\infty
&=\|\mathbf F\mathbf J\mathbf 1\|_\infty
=\|\mathbf F\mathbf 1\|_\infty
\leq 1-\delta<1.
\end{align}
Hence, the Neumann series theorem~\cite[Thm.~10]{Ozdemir2013} guarantees that $\mathbf I - \mathbf F\mathbf J$ is invertible on $\ell^\infty(\mathcal Y)$, with a bounded inverse given by
\(
(\mathbf I-\mathbf F\mathbf J)^{-1}
=\sum_{m=0}^{\infty}(\mathbf F\mathbf J)^m,
\)
where the series converges in operator norm. 
Therefore, we have
\begin{align}
\sum_{m=1}^{\infty}\Phi_m
= \sum_{m=1}^{\infty} \bm\pi^{\bm Y}
( \mathbf F\mathbf  J )^{m-1} \mathbf F \mathbf 1
= \bm\pi^{\bm Y} \left[ \sum_{m=0}^{\infty}
( \mathbf F\mathbf  J )^m \right]
\mathbf F \mathbf 1
= \bm\pi^{\bm Y} \left( \mathbf I - \mathbf F\mathbf  J \right)^{-1} \mathbf F \mathbf 1.
\label{eq:sum_Phi_random}
\end{align}
Finally, substituting~\eqref{eq:EL_random},~\eqref{eq:EL2_random}, and~\eqref{eq:sum_Phi_random} into~\eqref{eq:aoi_failure_expectation_random} yields~\eqref{eq:exact_aoi_random}, which completes the proof.
\end{proof}

When the backoff duration $H$ has bounded support with a maximum value $h_{\max}$, whether intrinsically or by imposing a truncation, the aggregate access-state DTMC $\bm Y$ has a state space of size $|\mathcal Y|=\binom{N+h_{\max}-1}{h_{\max}}$.
The dense matrix inversion involved in evaluating the exact AAoI expression in~\eqref{eq:exact_aoi_random} has a computational complexity of $\mathcal O(|\mathcal Y|^3)$.
In comparison, the inter-success-time-based approach in~\cite{Ngo2025Tcom} requires an augmented Markov chain that jointly captures the access state of the tagged user, the aggregate access-state of the remaining users, and the transmission outcome of the tagged user, resulting in a principal matrix dimension of order $h_{\text{max} } |\mathcal Y|$ and a corresponding dense computational complexity of $\mathcal O(h_{\text{max} }^3 |\mathcal Y|^3)$.
Thus, benefiting from the AAoI decomposition in Section~\ref{sec: Decomposition of Average AoI}, the computational complexity is reduced from $\mathcal O \left( h_{\text{max} }^3 \binom{N + h_{\text{max} } - 1}{h_{\text{max}}}^3 \right)$ to $\mathcal O\left( \binom{N + h_{\text{max} } - 1}{h_{\text{max}}}^3 \right)$.

\begin{remark}
For certain backoff distributions, the computational complexity can be further reduced by utilizing their intrinsic properties. 
For example, under geometric backoff, its memoryless property allows each user's access process to be represented by a two-state DTMC consisting of the $\mathrm{READY}$ and $\mathrm{BACKOFF}$ states~\cite{Buratto2025CL, Fantcom2025, Ngo2025Tcom}. 
Consequently, the aggregate access-state DTMC $\bm Y$ has only $N$ states, reducing the dense matrix inversion complexity to $\mathcal O(N^3)$ without truncating the backoff distribution.
\end{remark}

\noindent
\begin{remark}

Despite this complexity reduction, computing the exact AAoI via~\eqref{eq:exact_aoi_random} remains computationally demanding for large-scale networks, making the optimization of $((f_h)_{h \in \mathbb{N}_0}, p)$ even more challenging
due to the high-dimensional search space.
To overcome this difficulty, we present an asymptotic analysis in Sections~\ref{sec: Asymptotic AoI Analysis}--\ref{sec: Asymptotic Scaling Under Optimal Access}, 
which guides the selection of good $((f_h)_{h \in \mathbb{N}_0}, p)$ with significantly reduced complexity.

\end{remark}

\section{Asymptotic AAoI Analysis of the GBA}
\label{sec: Asymptotic AoI Analysis}

Based on the AAoI decomposition in Theorem~\ref{thm: decomposition of AoI}, we obtain
\begin{align}
\lim_{N\to\infty}\frac{\Delta_\mathrm{GBA}}{N}
& = \lim_{N\to\infty} \left[ \frac{\mathbb E[L^2]}{2N\mathbb E[L]} + \frac{\mathbb E[L]}{N} \sum_{m = 1}^{\infty}\Phi_m \right],
\label{eq:case2_normalized_aoi_random}
\end{align}
where $\{\Phi_m\}_{m\geq1}$ defined in~\eqref{eq:phim_random} depends on the instantaneous success probability of a transmission by the tagged user,  
\(
Q_t \triangleq \Pr \left( S_t = 1 \mid D_t = 1 \right)
\), 
in the stationary regime.
Accordingly, in this section, based on the Markovian modeling in Section~\ref{Sec: Markovmodeling}, we categorize the limiting behavior of $Q_t$ as $N\to\infty$ in the stationary regime and then investigate $\lim_{N\to\infty}\nicefrac{\Delta_\mathrm{GBA}}{N}$ for each case.

To facilitate the following asymptotic analysis, we define the asymptotic scaling parameters as
\begin{equation}\label{eq:asymptotic_scalings_random_q}
\begin{aligned}
\widehat{\mu}_{\infty} & \triangleq
\lim_{N\to\infty} \frac{\mathbb E[H]}{N},
\qquad
\widehat \nu_\infty  \triangleq
\lim_{N \to \infty} \frac{ \operatorname{Var}[H] }{ N^2 },
\qquad  \\
\widehat p_{\infty}
& \triangleq \lim_{N \to \infty} Np,
\qquad\quad
p_{\infty} \triangleq \lim_{N \to \infty}p.
\end{aligned}
\end{equation}

\subsection{Limiting Instantaneous Success Probability}
\label{sec: Limiting Instantaneous Success Probability}

By the condition that $S_t = 1$ as described in Section~\ref{sec: Network description}, we have
\begin{align}
Q_t = (1 - \varepsilon)(1 - p)^{Y_{0,t}}.
\label{eq:q_random}
\end{align}
Note that the value of $Q_t$ is generally time-varying for finite $N$, since it depends on the instantaneous number of the remaining users in the $\mathrm{READY}$ state, $Y_{0,t}$.
The access-state processes of the remaining users are mutually independent, so, for each slot $t$ in the stationary regime, $Y_{0,t}$ follows a binomial distribution, i.e.,
\begin{align}
Y_{0,t} \sim \operatorname{Binomial}
\left( N-1, \pi_0^{\bm X} \right),
\label{eq:Y0t_random}
\end{align}
where, from~\eqref{eq:pi_X_random}, we have
\(
\pi_0^{\bm X} = \frac{1}{ 1 + p\mathbb E[H] }.
\)
Then, by~\eqref{eq:q_random} and~\eqref{eq:Y0t_random}, the first moment and variance of $Q_t$ in the stationary regime can be calculated as
\begin{align}
\mathbb E[Q_t]
& = (1 - \varepsilon)
\left( 1 - \pi_0^{\bm X} p \right)^{N-1},
\label{eq:proof_mean_qt_random} \\
\operatorname{Var}[Q_t]
& = (1 - \varepsilon)^2
\left[ \left( 1 - \pi_0^{\bm X}p (2 - p) \right)^{N-1}
- \left( 1 - \pi_0^{\bm X} p \right)^{2(N-1)} \right].
\label{eq:proof_mean_var_q_random}
\end{align}

Next, we characterize the limiting behavior of $Q_t$ as $N \to \infty$ in the stationary regime.

\begin{lemma}
\label{lemma:asymptotic_success_prob_random}

Under the GBA, for each slot $t$ in the stationary regime, as $N \to \infty$, when
\begin{align}
\widehat{\mu}_{\infty} \in (0, \infty),
\qquad
\widehat p_{\infty} = \infty,
\qquad
p_{\infty} \in (0, 1),
\label{eq:conditionhold_random}
\end{align}
we have
\begin{align}
\lim_{N \to \infty} \mathbb E[Q_t]
& = (1 - \varepsilon) e^{-1/\widehat{\mu}_{\infty}},
\label{eq:mean_qt_random_limit} \\
\lim_{N \to \infty} \operatorname{Var}[Q_t]
& = (1 - \varepsilon)^2
\left( e^{-(2 - p_\infty)/\widehat{\mu}_{\infty}}
- e^{-2/\widehat{\mu}_{\infty}} \right)
> 0.
\label{eq:var_qt_random_limit}
\end{align}
In the remaining cases, we have
\begin{align}
\lim_{N\to\infty} \mathbb E[Q_t]
=
\begin{cases}
0,  
& \text{if } \widehat{\mu}_{\infty} = 0,\; \widehat p_{\infty} = \infty, \\
1 - \varepsilon,  
& \text{if } \widehat{\mu}_{\infty} = \infty
  \text{ or } \widehat p_{\infty} = 0, \\
(1 - \varepsilon) e^{ -\frac{ \widehat p_{\infty} }{
1 + \widehat{\mu}_{\infty} \widehat p_{\infty} } },
&  \text{if } \widehat{\mu}_{\infty} \in [0, \infty),
\; \widehat p_{\infty} \in (0, \infty), \\
(1 - \varepsilon) e^{-1/\widehat{\mu}_{\infty}},
& \text{if } \widehat{\mu}_{\infty} \in (0, \infty), \; \widehat p_{\infty} = \infty, \; p_\infty = 0,
\end{cases}
\label{eq:qcases_random}
\end{align}
\begin{align}
\lim_{N \to \infty} \operatorname{Var}[Q_t] & = 0,
\label{eq:var_q_zero_random} \\
Q_t - \mathbb E[Q_t] & \xrightarrow[N \to \infty]{\mathrm{Pr}} 0.
\label{eq:qconvergence_random}
\end{align}

\end{lemma}

\begin{proof}
See Appendix~\ref{prooflemma:asymptotic_success_prob_random}.
\end{proof}

By Lemma~\ref{lemma:asymptotic_success_prob_random}, for each slot $t$ in the stationary regime, the value of $\lim_{N\to\infty} \mathbb E[Q_t]$ depends only on
$\widehat{\mu}_\infty$ and $\widehat p_\infty$, i.e., the asymptotic scaling of $\mathbb E[H]$ and $p$, irrespective of the specific shape of the backoff distribution.
Thus, for notational convenience, we simply denote it by $q( \widehat{\mu}_\infty, \widehat p_\infty )$ hereafter.

\subsection{Asymptotic AAoI under~\eqref{eq:conditionhold_random}}
\label{sec:Lower_bound_random}

We characterize $\{\Phi_m\}_{m \geq 1}$ as ${N\to\infty}$ for the case in~\eqref{eq:conditionhold_random}.
When $m=1$, by~\eqref{eq:phim_random}, it is easy to obtain
\begin{align}
\lim_{N\to\infty}\Phi_1
= \lim_{N\to\infty} \left[ 1 - (1-\varepsilon)
\left( 1-\pi_0^{\bm X}p \right)^{N-1} \right] 
= 1 - q(\widehat{\mu}_\infty,\widehat p_\infty),
\label{eq:phi1_exact_random}
\end{align}
where
\(
q(\widehat{\mu}_\infty,\widehat p_\infty)
\)
is given by~\eqref{eq:mean_qt_random_limit}.
This is because, in the stationary regime, each non-tagged user transmits independently with stationary probability $\pi_0^{\bm X}p$ at an arbitrary transmission instant of the tagged user.
For $m \geq 2$, $\Phi_m$ depends on the joint transmission behavior of the non-tagged users across arbitrary $m$ consecutive transmission instants of the tagged user, $\{\ell_k\}_{k=k_0}^{k_0 + m -1}$. 
To characterize this dependence, for each $m \geq 2$, we apply a Poisson approximation to count the joint transmission patterns of the non-tagged users over $\{\ell_k\}_{k=k_0}^{k_0 + m -1}$.
By exploiting the association of the failure indicators over $\{\ell_k\}_{k = k_0}^{k_0 + m - 1}$ in the Poissonized system, we obtain a lower bound on $\liminf_{N \to \infty} \Phi_m$ for each $m \geq 2$.

\begin{lemma}
\label{lem:case2_failure_run_random_equalty}

Under the GBA with~\eqref{eq:conditionhold_random}, for each $m \geq 2$, we have
\begin{align}
\liminf_{N \to \infty} \Phi_m
\geq \big( 1 - q(\widehat{\mu}_\infty, \widehat p_\infty) \big)^m,
\label{eq:failure_run_lower_random}
\end{align}
where
\(
q(\widehat{\mu}_\infty,\widehat p_\infty)
\)
is given by~\eqref{eq:mean_qt_random_limit}.

\end{lemma}

\begin{proof}
   See Appendix~\ref{prooflem:case2_failure_run_random_equalty}.
\end{proof}

Lemma~\ref{lem:case2_failure_run_random_equalty} reveals a failure-clustering effect caused by the temporal dependence among consecutive transmission outcomes. 
Since the transmission decisions of a given non-tagged user across different transmission instants of the tagged user are coupled through its access-state evolution, the resulting interference across these instants is generally temporally dependent rather than independently regenerated.
This may increase the likelihood of repeated concurrent transmissions, resulting in an asymptotic probability of $m$ consecutive failures that is not smaller than the independent case with the same success probability $q(\widehat{\mu}_\infty, \widehat{p}_\infty)$.

\begin{remark}\label{remark: WaG_synchronization}

The inequality in~\eqref{eq:failure_run_lower_random} can be strict under specific backoff distributions.
In particular, under a deterministic backoff mechanism, 
if a non-tagged user transmits simultaneously with the tagged user, they will return to the $\mathrm{READY}$ state synchronously and may thus interfere again with non-vanishing probability $p_\infty \in (0,1)$. 
This exact post-collision synchronization, which is not guaranteed under non-deterministic backoff mechanisms, would yield stronger temporal dependence among consecutive failures of the tagged user, making the inequality in~\eqref{eq:failure_run_lower_random} strict.

\end{remark}

Based on~\eqref{eq:phi1_exact_random} and Lemma~\ref{lem:case2_failure_run_random_equalty}, we derive a lower bound on $\liminf_{N\to\infty} \nicefrac{\Delta_\mathrm{GBA}}{N}$ for the case in~\eqref{eq:conditionhold_random}.
\begin{theorem}
\label{thm:case2_aoi_penalty_random}

Under the GBA with~\eqref{eq:conditionhold_random}, we have
\begin{align}
\liminf_{N\to\infty} \frac{\Delta_\mathrm{GBA}}{N}
\geq &\; \widehat{\mu}_\infty
\left( \frac{ 1 }{ q(\widehat{\mu}_\infty,\widehat p_\infty) }
- \frac 1 2 \right)
+ \frac{ \widehat \nu_\infty }{ 2\widehat{\mu}_\infty },
\label{eq:case2_aoi_penalty_random}
\end{align}
where
\(
q(\widehat{\mu}_\infty,\widehat p_\infty)
\)
is given by~\eqref{eq:mean_qt_random_limit}.

\end{theorem}

\begin{proof}

Using~\eqref{eq:EL_random} and~\eqref{eq:EL2_random} yields
\begin{align}
\lim_{N\to\infty} \frac{\mathbb E[L]}{N}
& = \lim_{N\to\infty} \left[ \frac{\mathbb E[H]}{N} + \frac{1}{Np} \right]
= \widehat{\mu}_\infty,
\label{eq:case2_regular_aoi_limit0_random}  \\
\lim_{N\to\infty} \frac{ \mathbb E[L^2] }{ 2N\mathbb E[L] }
& = \lim_{N\to\infty} \frac{ \mathbb E[H^2] + \frac{2\mathbb E[H]}{p} + \frac{2-p}{p^2} }{ 2N \left( \mathbb E[H]+\frac1p \right) }
= \frac{\widehat{\mu}_\infty}{2} + \frac{ \widehat \nu_\infty }{ 2\widehat{\mu}_\infty }.
\label{eq:case2_regular_aoi_limit_random}
\end{align}
For any $M \geq 2$, we have
\begin{align}
\liminf_{N \to \infty} \sum_{m = 1}^{\infty} \Phi_m
& \geq
\liminf_{N\to\infty} \sum_{m = 1}^{M} \Phi_m
\geq \sum_{m = 1}^{M} \liminf_{N \to \infty} \Phi_m.
\label{eq:case2_failure_suV_Trunc_random}
\end{align}
Using~\eqref{eq:phi1_exact_random} and Lemma~\ref{lem:case2_failure_run_random_equalty} yields
\begin{align}
\liminf_{N\to\infty} \sum_{m = 1}^{\infty}\Phi_m
& \geq \sum_{m=1}^{M}
\left(1 - q(\widehat{\mu}_\infty,\widehat p_\infty) \right)^m.
\label{eq:case2_failure_sum_M_random}
\end{align}
Since~\eqref{eq:case2_failure_sum_M_random} holds for each $M \geq 2$ and
\(
q(\widehat{\mu}_\infty,\widehat p_\infty) \in (0, 1),
\)
letting $M \to \infty$ yields
\begin{align}
\liminf_{N\to\infty} \sum_{m = 1}^{\infty} \Phi_m
& \geq \sum_{m=1}^{\infty}
\left(1 - q(\widehat{\mu}_\infty,\widehat p_\infty)
\right)^m
= \frac{1 - q(\widehat{\mu}_\infty,\widehat p_\infty) }
{ q(\widehat{\mu}_\infty,\widehat p_\infty) }.
\label{eq:case2_failure_sum_limit_random}
\end{align}
Finally, substituting~\eqref{eq:case2_regular_aoi_limit0_random},~\eqref{eq:case2_regular_aoi_limit_random}, and~\eqref{eq:case2_failure_sum_limit_random} into~\eqref{eq:case2_normalized_aoi_random}, we obtain~\eqref{eq:case2_aoi_penalty_random}.
\end{proof}

\subsection{Asymptotic AAoI under~\eqref{eq:qconvergence_random}}
\label{sec: Closed-form AoI Expression with Deterministic Success Probability Random}

We next consider that~\eqref{eq:qconvergence_random} holds for the cases not in~\eqref{eq:conditionhold_random}.
Note that the convergence $Q_t - q(\hat{\mu}_\infty,\hat{p}_\infty) \xrightarrow[N\to\infty]{\mathrm{Pr}}0$ for each $t$ in the stationary regime does not directly imply that the probability of $m$ consecutive transmission failures converges to $(1-q(\hat{\mu}_\infty,\hat{p}_\infty))^m$, since the transmission outcomes may still be temporally dependent due to the evolution of the remaining users' access states. 
In the following lemma, we prove it through a recursive argument that shows the effect of such temporal dependence vanishes as $N \to \infty$ in the stationary regime.

\begin{lemma}
\label{lem:consecutive_failure_convergence}
Under the GBA with~\eqref{eq:qconvergence_random}, for each $m \ge 1$, we have
\begin{align}
\lim_{N\to\infty}\Phi_m
= \left( 1 - q(\hat\mu_\infty, \hat p_\infty) \right)^m,
\label{eq:consecutive_failure_convergence}
\end{align}
where $q(\hat\mu_\infty,\hat p_\infty)$ is given by~\eqref{eq:qcases_random}.
\end{lemma}

\begin{proof}
    See Appendix~\ref{proofoflemma_Phim}.
\end{proof}

Based on Lemma~\ref{lem:consecutive_failure_convergence}, we obtain a simple closed-form expression for $\lim_{N\to\infty}\nicefrac{\Delta_\mathrm{GBA}}{N}$ under~\eqref{eq:qconvergence_random}, 
without the need to explicitly reflect the state transitions in $\bm Y$.

\begin{theorem}
\label{theorem.asymptotic_NAAoI_cases_random}

Under the GBA, for the cases in~\eqref{eq:qcases_random}, we have
\begin{align}
\lim_{N\to\infty}\frac{\Delta_\mathrm{GBA}}{N}
= \begin{cases}
+\infty,
& \text{if } \widehat{\mu}_\infty=0, \; \widehat p_\infty=\infty, \\
& \text{or } \widehat{\mu}_\infty=\infty \text{ or }
\widehat p_\infty=0, \\
\big( \widehat{\mu}_\infty + \dfrac{1}{\widehat p_\infty} \big)
\big( \dfrac{1}{ q(\widehat{\mu}_\infty,\widehat p_\infty) } - \dfrac1 2 \big) 
\!+\! \dfrac{  \widehat \nu_\infty + \dfrac{1}{\widehat p_\infty^2}  }{
2( \widehat{\mu}_\infty + \dfrac{1}{\widehat p_\infty} ) },
&
\text{if }
\widehat{\mu}_\infty \in [0, \infty),
\widehat p_\infty \in (0, \infty),
\\
\widehat{\mu}_\infty
\left( \dfrac{1}{ q(\widehat{\mu}_\infty,\widehat p_\infty) } - \dfrac1 2 \right) 
+ \dfrac{ \widehat \nu_\infty } { 2\widehat{\mu}_\infty },
&
\text{if }
\widehat{\mu}_\infty \in (0, \infty), 
\widehat p_\infty = \infty, p_\infty = 0,
\end{cases}
\label{eq:asymptotic_NAAoI_cases_random}
\end{align}
where
$q(\widehat{\mu}_\infty,\widehat p_\infty)$ is given by~\eqref{eq:qcases_random}.

\end{theorem}

\begin{proof}

For the first case in~\eqref{eq:asymptotic_NAAoI_cases_random}, since the AAoI is lower bounded by one half of the average inter-success interval~\cite{Kadota2018ACM}, we have
\begin{align}
\frac{ \Delta_\mathrm{GBA} }{N} \geq
\frac{ 1 }{ 2 N \pi_0^{\bm X}p (1-\varepsilon)
\left( 1 - \pi_0^{\bm X} p \right)^{N-1} }.
\label{eq: DeltaN}
\end{align}
Using
\(
(1 - \pi_0^{\bm X} p)^{N-1} \leq e^{ - (N - 1) \pi_0^{\bm X} p}
\),
we have
\begin{align}
&\lim_{N\to\infty} N \pi_0^{\bm X} p (1 - \varepsilon) (1 - \pi_0^{\bm X} p)^{N-1} 
\leq
\lim_{N\to\infty} (1-\varepsilon) N \pi_0^{\bm X} p e^{-(N-1)\pi_0^{\bm X} p}
= 0,
\label{eq:success_rate_zero_random}
\end{align}
since $\lim_{N\to\infty} N \pi_0^{\bm X} p 
= \lim_{N\to\infty} \frac{ 1 }{ \nicefrac{\mathbb E[H]}{N} + \nicefrac 1 {N p} } = \infty$.
From~\eqref{eq: DeltaN}--\eqref{eq:success_rate_zero_random}, we obtain
\(
\lim_{N\to\infty} \nicefrac{\Delta_\mathrm{GBA}}{N}
= + \infty.
\)

For the second case in~\eqref{eq:asymptotic_NAAoI_cases_random}, from~\eqref{eq:EL_random} and~\eqref{eq:EL2_random}, we have
\begin{align}
\lim_{N \to \infty} \frac{ \mathbb E[L^2] }{ 2N\mathbb E[L] } 
\geq \lim_{N \to \infty} \frac{\mathbb E[L]}{2N}
= + \infty. \label{eq: EL2_firstcase}
\end{align}
Substituting~\eqref{eq: EL2_firstcase} into~\eqref{eq:case2_normalized_aoi_random}, we obtain
\(
\lim_{N \to \infty} \nicefrac{\Delta_\mathrm{GBA}}{N} = + \infty.
\)

For the third and fourth cases in~\eqref{eq:asymptotic_NAAoI_cases_random}, 
using~\eqref{eq:EL_random} and~\eqref{eq:EL2_random} yields
\begin{align}
\lim_{N\to\infty} \frac{\mathbb E[L]}{N}
& = \lim_{N\to\infty}
\left( \frac{\mathbb E[H]}{N} + \frac{1}{Np} \right) \notag \\
& =
\begin{cases}
\widehat{\mu}_\infty + \dfrac{1}{\widehat p_\infty},
& \text{if } \widehat{\mu}_\infty\in[0,\infty),\; \widehat p_\infty\in(0,\infty), \\
\widehat{\mu}_\infty,
& \text{if } \widehat{\mu}_\infty\in(0,\infty),\; \widehat p_\infty=\infty,\; p_\infty = 0,
\end{cases}
\label{eq:case_regular_EL_limit_random}
\end{align}
\begin{align}
&\lim_{N\to\infty} \frac{ \mathbb E[L^2] }{ 2N\mathbb E[L] }
= \lim_{N\to\infty} \frac{ \mathbb E[H^2] + \frac{2\mathbb E[H]}{p} + \frac{2-p}{p^2} }{ 2N \left( \mathbb E[H] + \frac 1 p \right) } \notag \\
& =
\begin{cases}
\dfrac 1 2
\left( \widehat{\mu}_\infty + \dfrac{1}{\widehat p_\infty} \right)
+ \dfrac{ \widehat \nu_\infty + \dfrac{1}{\widehat p_\infty^2} }
{2 \left( \widehat{\mu}_\infty + \dfrac{1}{\widehat p_\infty} \right) },
& \text{if } \widehat{\mu}_\infty \in [0,\infty), \widehat p_\infty\in(0,\infty),
\\
\dfrac{\widehat{\mu}_\infty}{2} +
\dfrac{\widehat \nu_\infty}{2\widehat{\mu}_\infty},
& \text{if } \widehat{\mu}_\infty\in(0,\infty), \widehat p_\infty=\infty,\; p_\infty=0.
\end{cases}
\label{eq:case_regular_EL2_limit_random}
\end{align}
Since $Q_t - q(\widehat {\mu}_{\infty}, \, \widehat p_{\infty} ) \xrightarrow[N \to \infty]{\Pr} 0$ for each $t$ in the stationary regime, by the dominated convergence theorem~\cite[Thm.~1.5.8]{Durrett2019} and Lemma~\ref{lem:consecutive_failure_convergence}, we have
\begin{align}
\lim_{N\to\infty} \sum_{m=1}^{\infty}\Phi_m
= \sum_{m=1}^{\infty} \lim_{N\to\infty}\Phi_m
= \sum_{m=1}^{\infty}(1 - q(\hat\mu_\infty,\hat p_\infty))^m
= \frac{1 - q(\hat\mu_\infty,\hat p_\infty)}{q(\hat\mu_\infty,\hat p_\infty)}.
\label{eq: limNtoinftyPhim}
\end{align}
We provide a detailed proof of~\eqref{eq: limNtoinftyPhim} in Appendix~\ref{proofoflemmauniforminter}.
Substituting~\eqref{eq:case_regular_EL_limit_random}--\eqref{eq: limNtoinftyPhim} into~\eqref{eq:case2_normalized_aoi_random}
gives the third and fourth cases in~\eqref{eq:asymptotic_NAAoI_cases_random}.

Combining all the above cases yields~\eqref{eq:asymptotic_NAAoI_cases_random}.
\end{proof}

We next interpret the scaling limit $\lim_{N\to\infty}\nicefrac{\Delta_\mathrm{GBA}}{N}$ in Theorem~\ref{theorem.asymptotic_NAAoI_cases_random} by discussing the access behavior in each case separately.

\begin{itemize}[leftmargin=*]

\item When $\widehat{\mu}_\infty=0$ and $\widehat p_\infty=\infty$, the aggregate transmission load goes to infinity, and hence 
\(
Q_t \xrightarrow[N \to \infty]{\mathrm{Pr}} 0.
\)
As a result,  $\lim_{N\to\infty}\nicefrac{\Delta_\mathrm{GBA}}{N}$ diverges despite the increasingly frequent transmissions.

\item When $\widehat{\mu}_\infty=\infty$ or $\widehat p_\infty=0$, we have $Q_t \xrightarrow[N \to \infty]{\mathrm{Pr}} 1 - \varepsilon$, which indicates that collisions asymptotically vanish.
However, from~\eqref{eq:EL_random}, we have
$\lim_{N\to\infty}
 \nicefrac{\mathbb E[L]} {N}
= \lim_{N\to\infty}
\left[ \nicefrac{\mathbb E[H]}{N} + \nicefrac 1 {N p} \right]
= +\infty$,
so that the inter-transmission interval grows faster than the network size.
Thus, $\lim_{N \to \infty}\nicefrac{\Delta_\mathrm{GBA}}{N}$ also diverges in this case due to overly conservative channel access.

\item  For the last two cases in~\eqref{eq:asymptotic_NAAoI_cases_random},
the aggregate transmission load converges to a finite positive value when $\widehat \nu_\infty < \infty$, resulting in a strictly positive
\(
q(\widehat{\mu}_\infty,\widehat p_\infty)
\in(0,1-\varepsilon),
\)
while
\(
\lim_{N\to\infty} \nicefrac{\mathbb E[L] }{N}
\)
remains finite in both cases.
Thus, $\lim_{N\to\infty}\nicefrac{\Delta_\mathrm{GBA}}{N}$ remains finite.
\end{itemize}

\section{Asymptotic Scaling Under Asymptotically Optimal GBA}
\label{sec: Asymptotic Scaling Under Optimal Access}

Based on the asymptotic analysis in Section~\ref{sec: Asymptotic AoI Analysis}, we present our main results on the asymptotic scaling of the AAoI under asymptotically optimal GBA.

\subsection{Asymptotic Scaling}

Denote by $\Delta^*_\mathrm{GBA}$ the minimum AAoI achievable in the GBA. 
We derive $\lim_{N\to\infty} \nicefrac{\Delta^*_\mathrm{GBA}}{N}$ and establish a set of sufficient conditions on the access parameters $H$ and $p$ for achieving it.
Let $W_0(\cdot)$ denote the principal branch of the Lambert $W$ function~\cite{Corless1996Lambert}: for a given $z \in [\nicefrac{-1}{e}, \infty)$, the value $W_0(z)$ is the unique real number $\omega \ge -1$ satisfying $\omega e^{\omega} = z$.

\begin{theorem}
\label{thm:asymptotic_optimal_random_backoff}

Under the GBA, we have
\begin{align}
\lim_{N\to\infty} \frac{\Delta^*_\mathrm{GBA}}{N}
= \frac{ -1 }{ 2 W_0 \left( \frac{\varepsilon-1}{2e} \right) },
\label{eq:minimum_asymptotic_NAAoI_random}
\end{align}
which can be achieved by setting
\begin{subequations} \label{eq:optimalcondition_sum}
\begin{align}
\lim_{N\to\infty} \frac{\mathbb E[H]}{N}
& = \frac{1}{1 + W_0 \left(\frac{\varepsilon-1}{2e}\right)},
\label{eq:optimal_mean_condition_random} \\
\lim_{N\to\infty} \frac{\operatorname{Var}[H]}{N^2}
& = 0,
\label{eq:optimal_variance_condition_random} \\
\lim_{N\to\infty} p
& = 0,
\label{eq:optimal_p_condition_random} \\
\lim_{N\to\infty} N p
& = \infty.
\label{eq:optimal_Np_condition_random}
\end{align}
\end{subequations}
\end{theorem}
\begin{proof}
By comparing Theorems~\ref{thm:case2_aoi_penalty_random} and~\ref{theorem.asymptotic_NAAoI_cases_random}, we only need to consider the last two cases in Theorem~\ref{theorem.asymptotic_NAAoI_cases_random}.
Define
\begin{align}
\psi(\beta) \triangleq
\beta \left[ \frac{ e^{1/\beta} }{ 1 - \varepsilon } - \frac 1 2
\right], \qquad \beta \in (0, \infty).
\label{eq:g_beta_random}
\end{align}
For the third case in~\eqref{eq:asymptotic_NAAoI_cases_random}, we have
\begin{align}
\lim_{N\to\infty} \frac{\Delta_\mathrm{GBA}}{N}
& = \psi\left( \widehat{\mu}_\infty + \frac{1}{\widehat p_\infty}  \right) + \frac{ \widehat \nu_\infty + 1/\widehat p_\infty^2 }{ 2\left( \widehat{\mu}_\infty + 1/\widehat p_\infty  \right) }
> \psi \left( \widehat{\mu}_\infty + \frac{1}{\widehat p_\infty} \right).
\label{eq:finite_phat_random}
\end{align}
For the fourth case in~\eqref{eq:asymptotic_NAAoI_cases_random}, we have
\begin{align}
\lim_{N\to\infty} \frac{\Delta_\mathrm{GBA}}{N}
& = \psi(\widehat{\mu}_\infty) + \frac{\widehat \nu_\infty}{2\widehat{\mu}_\infty} 
\geq \psi(\widehat{\mu}_\infty).
\label{eq:infinite_phat_pzero_lower_random}
\end{align}
Then, we have
\begin{align}
\liminf_{N\to\infty} \frac{\Delta_\mathrm{GBA}}{N}
\geq \inf_{\beta > 0} \psi(\beta).
\label{eq:global_lower_bound_random}
\end{align}
It is easy to verify that $\psi(\beta)$ is strictly convex on $(0, \infty)$ and hence has a unique minimizer, denoted by $\beta^*$.
Solving
\(
\psi'(\beta) = 0
\)
yields
\begin{align}
\beta^* & = \frac1{ 1 + W_0 \left( \frac{\varepsilon-1}{2e} \right) },  \\
\psi(\beta^*) & = \beta^* \left[ \frac{ e^{1/\beta^*} }{1 - \varepsilon} - \frac 1 2 \right]
= \frac{- 1}{2W_0 \left( \frac{\varepsilon-1}{2e} \right) }.
\label{eq:g_beta_star_random}
\end{align}
Combining~\eqref{eq:global_lower_bound_random} and~\eqref{eq:g_beta_star_random},
we conclude that
\begin{align}
\liminf_{N\to\infty} \frac{\Delta_\mathrm{GBA}}{N}
\geq
\frac{-1}{2W_0 \left(\frac{\varepsilon-1}{2e}\right)}.
\label{eq:universal_optimal_lower_random}
\end{align}

On the other hand, substituting~\eqref{eq:optimalcondition_sum} into the fourth case in~\eqref{eq:asymptotic_NAAoI_cases_random} yields
\begin{align}
\lim_{N\to\infty} \frac{\Delta_\mathrm{GBA}}{N}
& = \beta^* \left[ \frac{e^{1/\beta^*}}{1-\varepsilon}
- \frac 1 2 \right]
= \frac{-1}{2W_0 \left(\frac{\varepsilon-1}{2e}\right)}.
\label{eq:achievability_optimal_random}
\end{align}
Thus, the lower bound in~\eqref{eq:universal_optimal_lower_random} is achievable, 
which proves~\eqref{eq:minimum_asymptotic_NAAoI_random} and shows that~\eqref{eq:optimalcondition_sum} constitutes a set of sufficient conditions for achieving the minimum.
\end{proof}

\begin{figure}[htbp]
	\centering
    \subfigure[ {$W_0(\frac{\varepsilon-1}{2e})$.} ]{
    \centering
    \label{fig: Lambert_W0}
    \includegraphics[height = 2.15in]{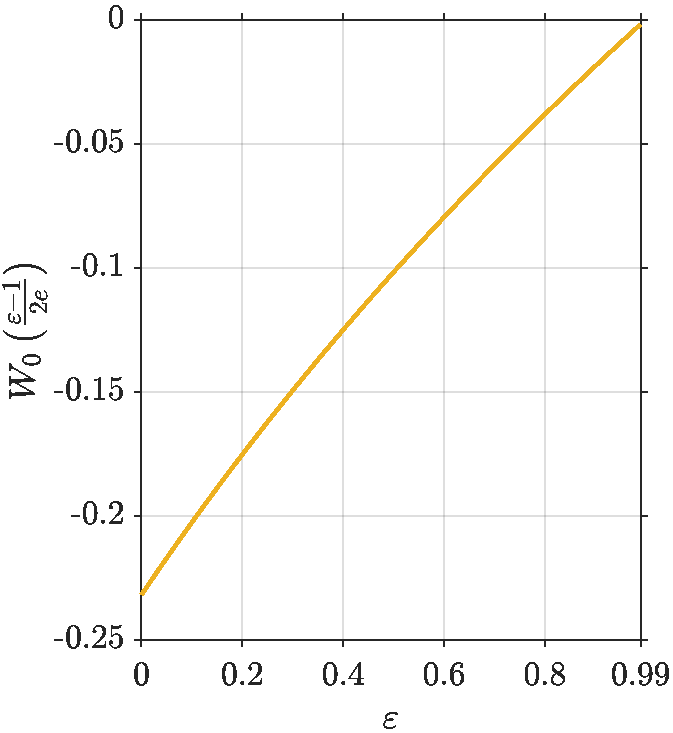}
}
    \subfigure[{ $\lim_{N\to\infty} {\Delta^*_\mathrm{GBA}}/{N}$.}]{
    \centering
    \label{fig: Lambert_Delta}
    \includegraphics[height = 2.15in]{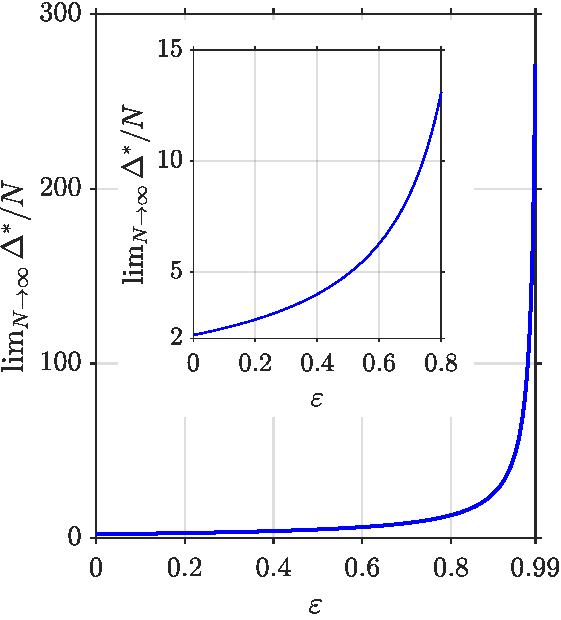}
}
    \subfigure[ { $\lim_{N\to\infty} \mathbb E[H]/N$.} ]{
    \centering
    \label{fig: Lamber_H}
    \includegraphics[height = 2.15in]{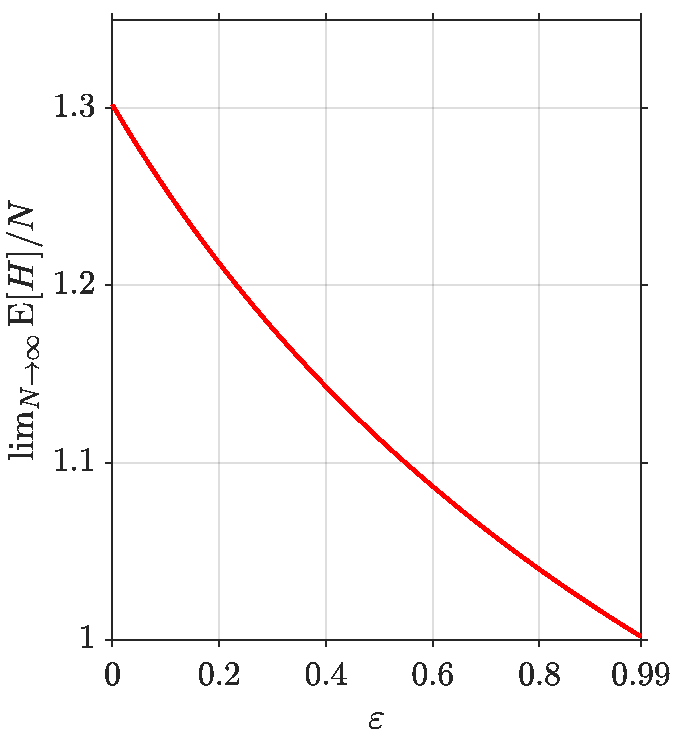}
}
	\caption{$W_0(\frac{\varepsilon-1}{2e})$, $\lim_{N\to\infty} \nicefrac{\Delta^*_\mathrm{GBA}}{N}$, and the corresponding $\lim_{N\to\infty} \nicefrac{\mathbb E[H]}{N}$ versus $\varepsilon\in [0,1)$.}
	\label{fig: Lambert_function}
\end{figure}

As illustrated in Fig.~\ref{fig: Lambert_function}, 
due to their dependence on $W_0(\frac{\varepsilon-1}{2e})$, $\lim_{N\to\infty} \nicefrac{\Delta^*_\mathrm{GBA}}{N}$ grows with $\varepsilon$ at an accelerating rate $\nicefrac{e}{(1-\varepsilon)^2}$ (see the proof of Prop.~\ref{prop:gap}), while the corresponding $\lim_{N\to\infty} \nicefrac{\mathbb E[H]}{N}$ exhibits a much smoother, approximately linear decreasing trend.
The underlying reason is that the AAoI degradation caused by channel errors increasingly outweighs the benefit of even the most judicious reduction in the mean backoff time, and zero feedback further amplifies this degradation; 
shortening the backoff to compensate for channel errors also raises the collision probability, so only a modest adjustment is warranted.

\begin{remark}\label{remark: asymptotic analysis}

The sufficient conditions in~\eqref{eq:optimalcondition_sum} can be understood from the following tradeoff.
As $N\to \infty$, the backoff period $H$ must have a concentrated distribution, whose mean scales as $\Theta(N)$, as required by~\eqref{eq:optimal_mean_condition_random}, and normalized variance vanishes, as required by~\eqref{eq:optimal_variance_condition_random}. 
This ensures that the mean provides a dominant $\Theta(N)$ contribution to the inter-transmission interval of a user while the variability penalty becomes asymptotically negligible.
Meanwhile, the transmission probability $p$ is constrained from both sides: $p$ must tend to zero as $N \to \infty$, as required by~\eqref{eq:optimal_p_condition_random}, so that transmissions of different users are decorrelated rather than temporally aligned, 
and $1/p$ must remain $o(N)$, as required by~\eqref{eq:optimal_Np_condition_random}, so that the random sojourn in the $\mathrm{READY}$ state occupies only a vanishing fraction of the inter-transmission interval, thereby making the variability effect negligible.

\end{remark}

Furthermore, under asymptotically optimal GBA satisfying the conditions in~\eqref{eq:optimalcondition_sum}, we investigate the expected number of transmissions per slot, denoted by $\lambda^o_\mathrm{GBA}$, and the throughput (i.e., the expected number of successful transmissions per slot), denoted by $\theta^o_\mathrm{GBA}$. 

\begin{proposition} \label{prop.throughput}
    Under asymptotically optimal GBA satisfying the conditions in~\eqref{eq:optimalcondition_sum}, we have
    \begin{subequations} \label{eq: finalGoUo}
    \begin{align}
        \lim_{N \to \infty} \lambda^o_\mathrm{GBA} 
      &  = \Big( 1 + W_0  \Big( \frac{\varepsilon - 1} {2e} \Big) \Big),  \\
        \lim_{N \to \infty} \theta^o_\mathrm{GBA} 
      &  = - 2 W_0 \Big( \frac{\varepsilon - 1} {2e} \Big)  \Big( 1 + W_0 \Big( \frac{\varepsilon - 1} {2e} \Big) \Big)  .
    \end{align}
    \end{subequations}
\end{proposition}

\begin{proof}

Under the GBA with the conditions in~\eqref{eq:optimalcondition_sum},
by~\eqref{eq:pi_X_random},~\eqref{eq:qcases_random}, we have
\begin{subequations} \label{eq: GoUo}
\begin{align}  
        \lim_{N \to \infty} \lambda^o_\mathrm{GBA} 
        = \lim_{N \to \infty} N \pi_{0}^{\bm X}p 
     & = \frac{ 1 }{\nicefrac{1}{\widehat p_{\infty} } +  {\widehat \mu_{\infty} } },   \\
        \lim_{N \to \infty} \theta^o_\mathrm{GBA} 
        = \lim_{N \to \infty} N \pi_{0}^{\bm X}p \mathbb E[Q_t] 
        & =  \frac{ (1 - \varepsilon) e^{-1/ \widehat \mu_{\infty} } }{\nicefrac{1}{\widehat p_{\infty} } +  {\widehat \mu_{\infty} } }. 
    \end{align}
\end{subequations}
Substituting~\eqref{eq:optimalcondition_sum} into~\eqref{eq: GoUo}, we obtain~\eqref{eq: finalGoUo}.
\end{proof}

Specifically, we examine the implications of Theorem~\ref{thm:asymptotic_optimal_random_backoff} and Prop.~\ref{prop.throughput} under zero channel errors (i.e., $\varepsilon = 0$), which facilitates a direct comparison with classical feedback-based and feedback-free protocols~\cite{Yavascan2021JSAC, Chen2022TIT, Yates2017ISIT} as listed in Table~\ref{TABLE: comparison of optimized parameters}.

\begin{corollary}
\label{cor:no_channel_erasures}

Under the GBA with no channel errors (i.e., $\varepsilon = 0$), we have
\begin{align}
\lim_{N\to\infty} \frac{\Delta^*_\mathrm{GBA}}{N} \approx 2.156,
\end{align}
which can be achieved by setting
\begin{subequations} \label{eq:optimal_H_vare0}
\begin{align}
\lim_{N\to\infty} \frac{\mathbb E[H]}{N}
& \approx 1.302, \\
\lim_{N\to\infty} \frac{\operatorname{Var}[H]}{N^2}
& = 0, \\
\lim_{N\to\infty} p
& = 0, \\
\lim_{N\to\infty} N p
& = + \infty .
\end{align}
\end{subequations}
Furthermore, under the above conditions, we have
\begin{subequations}
\begin{align}
\lim_{N \to \infty} \lambda^o_\mathrm{GBA} & \approx 0.768, \\
\lim_{N \to \infty} \theta^o_\mathrm{GBA}  & \approx 0.356.
\end{align}
\end{subequations}

\end{corollary}

\subsection{Concrete Backoff Mechanisms}
\label{subsec:optimal_backoff_examples}

It is easy to check that the following backoff distributions satisfy the conditions in~\eqref{eq:optimalcondition_sum} for achieving $\lim_{N\to\infty} \nicefrac{\Delta^*_\mathrm{GBA}}{N}$.
 \begin{enumerate}

    \item Window-based discrete uniform backoff with the PMF
    \begin{align}\label{eq:uniform}
    f_h =
    \begin{cases}
    \dfrac{1}{2w + 1},
    & \text{if } h = h_\mathrm{c} - w, \ldots, h_\mathrm{c} + w, \\
    0, & \text{otherwise},
    \end{cases}
    \end{align}
    where
    \begin{equation}\label{eq:uniform_condition}
        \lim_{N\to\infty}\frac{h_{c}}{N} = \frac{1}{1 + W_0 \left(\frac{\varepsilon-1}{2e}\right)}, \quad
    \lim_{N\to\infty}\frac{w}{N} = 0,
    \quad 0 \leq w \leq \min \{ h_\mathrm{c}, h_{\max} - h_\mathrm{c} \}.
    \end{equation}
    Obviously, when $w=0$, this reduces to a deterministic backoff mechanism.

    \item Truncated discrete Gaussian backoff with the PMF
    \begin{align}\label{eq:Gaussian}
    f_h = 
    \begin{cases}
    \dfrac{\exp\left(-\frac{(h - h_\mathrm{c})^2}{2\sigma^2}\right)}
    {\sum_{j = h_\mathrm{c} - w}^{h_\mathrm{c} + w}
    \exp\left(-\frac{(j - h_\mathrm{c})^2}{2\sigma^2}\right)},
    & \text{if }h = h_\mathrm{c} - w, \ldots, h_\mathrm{c} + w, \\
    0, & \text{otherwise},
    \end{cases}
    \end{align}
    where
    \begin{equation}\label{eq:Gaussian_condition}
        \lim_{N\to\infty}\frac{h_\mathrm{c}}{N} = \frac{1}{1 + W_0 \left(\frac{\varepsilon-1}{2e}\right)},
    \, \quad
    \lim_{N\to\infty} \frac{\sigma^2}{N^2} = 0, 
    \quad  0 \leq w \leq \min \{ h_\mathrm{c}, h_{\max} - h_\mathrm{c} \}.
    \end{equation}
\end{enumerate}

In contrast, some popular backoff mechanisms known to perform well in throughput-oriented random access, such as geometric backoff~\cite{Buratto2025CL, Fantcom2025, Ngo2025Tcom}, truncated geometric backoff~\cite{Cordeschi2024ToN}, and discrete uniform backoff~\cite{Hu2022TWC}, fail to satisfy the conditions in~\eqref{eq:optimalcondition_sum}.

\section{Lower Bounds and Gap Analysis} \label{sec:bound}
To assess how well the protocol structure of the GBA is designed relative to other possible protocols, we establish two lower bounds on the AAoI achievable under feedback-free random access. 
The resulting gap quantifies the room left for improvement.

Let $\zeta_{\mathrm{ZF}}$ denote the maximum sum conflict-free transmission rate achievable in feedback-free random access.
Note that $\zeta_{\mathrm{ZF}}=1$ when user identity is allowed to be exploited to differentiate individual transmission patterns, e.g., by assigning each user a distinct scheduler~\cite{Liu2024TMC, Liyanaarachchi2026TIT, Liu2026TIT}. 
The first bound is derived under a genie-aided relaxation in which all the users are perfectly coordinated with the sum transmission rate constraint $\zeta_{\mathrm{ZF}}$, yet no feedback is provided by the AP.
This relaxed problem is equivalent to rate-constrained feedback-free downlink scheduling with multiple sources, so the lower bound derived in our recent work~\cite[Thm.~2]{Zhu2026tcom} for that setting remains valid here.
\begin{theorem}\label{thm:bound1}
  Under feedback-free random access for finite-$N$ networks, we have
  \begin{equation}
  \label{eq: lowerbound_1}
      \Delta \geq  \frac{N(1+\varepsilon)}{2\zeta_{\mathrm{ZF}}(1-\varepsilon)}
+\frac{1}{2}.
  \end{equation}
\end{theorem}

The second bound is derived by further exploiting the sum conflict-free transmission rate limit $(1-\nicefrac{1}{N})^{N-1}$ that arises when all the users 
satisfy certain technical conditions.
Under these conditions, user identity \textit{cannot} be exploited.
\begin{proposition}\label{thm:bound2}
Let $\mathcal C_t$ denote the common information available before slot $t$. 
Under feedback-free random access for finite-$N$ networks that satisfies either of the following conditions:
\begin{enumerate}[label=(\roman*)]
\item Slot-wise conditional i.i.d. condition: for each $t$, 
\begin{align}
 \Pr \left(\bigcap_{n=1}^N\{D_{n,t}=d_n\}\;\Big|\;\mathcal{C}_t\right)
=\prod_{n=1}^N \tau_t^{\,d_n}(1-\tau_t)^{1-d_n},  
\qquad \forall\,d_1,\dots,d_N\in\{0,1\},
\label{eq: condition_1}
\end{align}
where $\tau_t \in [0,1]$;

\item 
Asymptotic conditional i.i.d. and convergence condition:
there exists a constant $\tau \in [0,1]$ such that
\begin{align}
\mathbb \Pr \left(\bigcap_{n=1}^N\{D_{n,t}=d_n\}\;\Big|\;\mathcal{C}_t\right) \xrightarrow[t \to \infty]{\Pr} \prod_{n=1}^N \tau^{\,d_n}(1 - \tau)^{1 - d_n},
\qquad \forall\,d_1,\dots,d_N\in\{0,1\},
\label{eq: condition_2}
\end{align}
\end{enumerate}
we have
  \begin{equation}
  \label{eq: lowerbound_2}
      \Delta \geq  \frac{N(1+\varepsilon)}{2(1-\frac1N)^{N-1}(1-\varepsilon)} + \frac{1}{2}.
  \end{equation}
\end{proposition}
\begin{proof}
Note that
\(
\Pr\left(\sum_{n=1}^N D_{n,t}=1\right)
\)
denotes the probability that exactly one user transmits in slot $t$.
We first establish an upper bound on this probability under condition (i).
By the law of total expectation, from~\eqref{eq: condition_1}, we have
\begin{align}
\Pr\left(\sum_{n=1}^N D_{n,t}=1\right)
&=\mathbb E\left[
\Pr\left(\sum_{n=1}^N D_{n,t}=1
\Big|\mathcal C_t\right)\right]\notag\\
&=\mathbb E\left[N\tau_t(1-\tau_t)^{N-1}\right]
\leq \left(1-\frac1N\right)^{N-1}.
\end{align}
Averaging over $t$ yields
\begin{align}
\limsup_{T\to\infty}\frac1T\sum_{t=0}^{T-1}
\Pr\left(\sum_{n=1}^N D_{n,t}=1\right)
\leq \left(1-\frac1N\right)^{N-1}.
\label{eq: throught_1}
\end{align}

In the following, we analyze the second condition. 
For each $n\in\mathcal N$, by~\eqref{eq: condition_2}, we have
\begin{align}
\Pr(D_{n,t}=1,D_{j,t}=0,\ \forall j\neq n
\mid\mathcal C_t)
\xrightarrow[t\to\infty]{\Pr}
\tau(1-\tau)^{N-1}.
\label{eq: PrDnt}
\end{align}
Since these conditional probabilities in~\eqref{eq: PrDnt} are bounded between $0$ and $1$, their expectations converge to the same limit. 
By the law of total expectation, from~\eqref{eq: PrDnt}, we have
\begin{align}
\lim_{t\to\infty} \Pr\left(\sum_{n=1}^N D_{n,t}=1\right)
& = \sum_{n=1}^N \lim_{t\to\infty}
\mathbb E\left[ \Pr(D_{n,t}=1,D_{j,t}=0,\ \forall j\neq n \big|\mathcal C_t) \right]\notag\\
& = N\tau(1-\tau)^{N-1}
\leq \left(1-\frac1N\right)^{N-1}.
\label{eq: throughput_2}
\end{align}
Then, by the Cesàro mean theorem and~\eqref{eq: throughput_2}, we obtain
\begin{align}
\lim_{T\to\infty}\frac1T\sum_{t=0}^{T-1} \Pr\left(\sum_{n=1}^N D_{n,t}=1\right)
\leq \left(1-\frac1N\right)^{N-1}.
\label{eq: zeta_throughput}
\end{align}
Thus, substituting~\eqref{eq: throught_1} and~\eqref{eq: zeta_throughput} into~\eqref{eq: lowerbound_1}, respectively, yields~\eqref{eq: lowerbound_2}.
\end{proof}

\begin{remark}
Conditions (i)--(ii) in Prop.~\ref{thm:bound2} cover a broad class of feedback-free random access schemes. 
For example, Condition (i) is satisfied by the slotted ALOHA~\cite{Yates2017ISIT} and the synchronous fixed-length frame-slotted ALOHA~\cite{Wang2023TCOM},
while Condition (ii) is satisfied by
these two schemes as well as by the GBA family~\cite{Buratto2025CL,Ngo2025Tcom,Fantcom2025} and the ALOHA-type protocol~\cite{Zhu2026ICC}. 

\end{remark}

\begin{figure}[htbp]
    \centering
    \includegraphics[width = 0.65\linewidth]{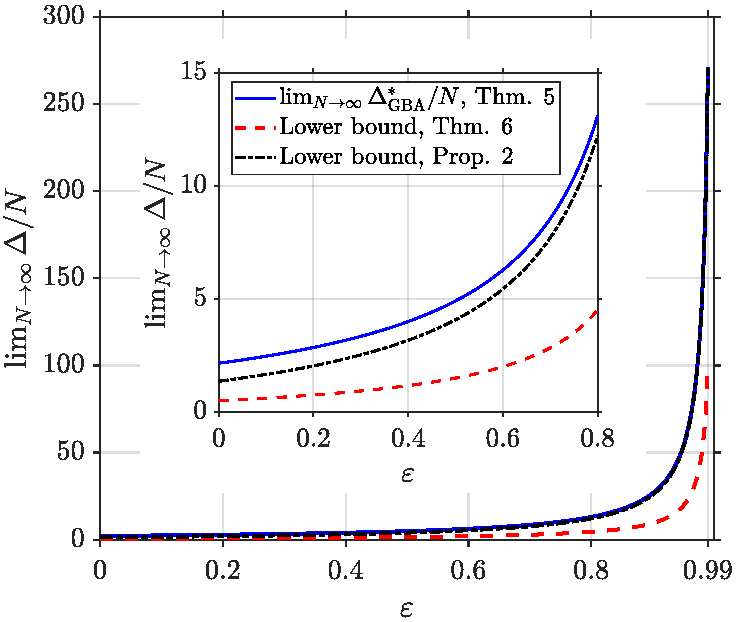}
    \caption {$\lim_{N\to\infty} \nicefrac{\Delta^*_\mathrm{GBA}}{N}$ and corresponding lower bounds in Theorem~\ref{thm:bound1}, Prop.~\ref{thm:bound2} versus $\varepsilon \in [0,1)$.}	
    \label{fig: lowerbound_compare}
\end{figure}

As shown in Table~\ref{TABLE: comparison of bounds}, in contrast to the existing bounds~\cite{Kadota2018ACM, Ceran2021JSAC, Chen2022TIT}, our bounds explicitly account for the impact of zero feedback through the factor $\nicefrac{1+\varepsilon}{1-\varepsilon}$, which becomes increasingly pronounced as the channel degrades. 
Fig.~\ref{fig: lowerbound_compare} compares $\lim_{N\to\infty} \nicefrac{\Delta^*_\mathrm{GBA}}{N}$ in Theorem~\ref{thm:asymptotic_optimal_random_backoff} and our bounds under $N\to\infty$ for $\varepsilon \in [0,1)$.
We observe that $\lim_{N\to\infty} \nicefrac{\Delta^*_\mathrm{GBA}}{N}$ consistently stays very close to the bound in Prop.~\ref{thm:bound2}.
The remaining gap is quantified below.
\begin{proposition}\label{prop:gap}
  Let $\mathrm{LB}_2$ denote the lower bound in Prop.~\ref{thm:bound2}.
  For any channel error probability $\varepsilon\in[0,1)$, we have 
  \begin{equation}
      \lim_{N\to\infty} \frac{\Delta^*_\mathrm{GBA}}{N}-\lim_{N\to\infty} \frac{\mathrm{LB}_2}{N} \in 
      \Big[ \frac{-1}{2W_0(\frac{-1}{2e})} - \frac{e}{2}, \frac{e-1}{2} \Big)
      \approx \big[ 0.796, 0.859\big).
  \end{equation}
\end{proposition}

\begin{proof}
Let $\omega = W_0\left(\frac{\varepsilon-1}{2e}\right)$. 
By the definition of the Lambert $W$ function, we have
\begin{align}
1 - \varepsilon = -2 e \omega e^\omega, \qquad -1 < \omega < 0.
\end{align}
Hence, we have
\begin{align}
\label{eq: Depsilon}
\lim_{N\to\infty} \frac{\Delta^*_\mathrm{GBA}}{N}-\lim_{N\to\infty} \frac{\mathrm{LB}_2}{N} 
= -\frac{1}{2\omega} - \frac{e(1 + \varepsilon)}{2(1 - \varepsilon)} 
= \frac{e^{-\omega}-1}{2\omega} + \frac{e}{2}, \qquad \varepsilon \in [0,1).
\end{align}
Differentiating~\eqref{eq: Depsilon} with respect to $\varepsilon$ yields
\begin{align}
\frac{\partial}{\partial \varepsilon}
\left(\frac{e^{-\omega}-1}{2\omega} + \frac{e}{2} \right)
=\frac{1-(1 + \omega)e^{-\omega}}{2\omega^2}
\frac{\omega}{(\varepsilon - 1)(1 + \omega)}>0, \qquad \varepsilon \in [0,1),
\end{align}
which follows from $\ln(1 + \omega) < \omega$ for $-1 < \omega < 0$.
Hence,~\eqref{eq: Depsilon} is strictly increasing on $\varepsilon \in [0, 1)$ and takes values in $\big[ \nicefrac{-1}{2W_0(\frac{-1}{2e})} - \nicefrac{e}{2}, \nicefrac{e-1}{2} \big)$.
\end{proof}

\section{Numerical Results}
\label{sec: numerical results}

In this section, we present numerical and simulation results to validate the theoretical findings and evaluate the proposed design against related access policies.
First, we verify the exact AAoI analysis in Section~\ref{sec: Exact AoI Analysis}.
Then, we evaluate the finite-$N$ AAoI of asymptotically optimal GBA obeying Theorem~\ref{thm:asymptotic_optimal_random_backoff}, together with the WaG (i.e., the GBA with deterministic backoff) with the approximation-optimized parameters~\cite{Fantcom2025}\footnote{Although~\cite{Fantcom2025} considered no channel errors (i.e., $\varepsilon=0$), its analytical framework can be easily extended to $\varepsilon>0$.}, the optimal geometric-backoff ALOHA scheme (i.e., the GBA with geometric backoff)~\cite{Buratto2025CL, Ngo2025Tcom, Fantcom2025}, and the optimal slotted ALOHA (i.e., the GBA with no backoff)~\cite{Yates2017ISIT}.
Each simulation result is obtained from $100$ independent runs, each lasting $10^6$ slots.

\subsection{Accuracy of the Exact AAoI Analysis}

\begin{figure}[htbp]
    \centering
    \includegraphics[width = 0.7\linewidth]{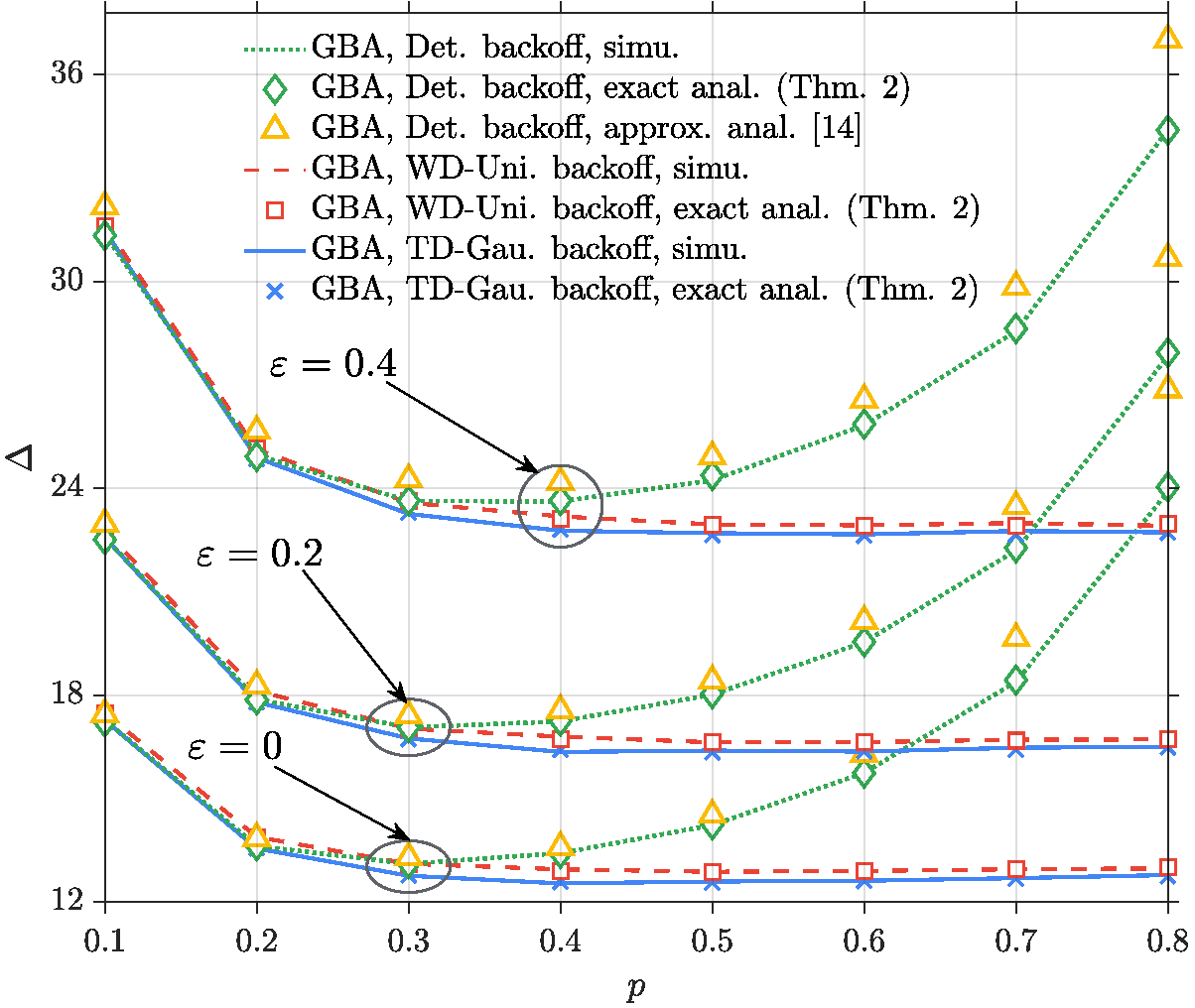}
    \caption{{AAoI of the GBA with different backoff distributions, $p$ and $\varepsilon$ for $N = 6$.}}	
    \label{fig: verus H or p}
\end{figure}

Fig.~\ref{fig: verus H or p} compares the AAoI obtained from the exact analysis in Theorem~\ref{thm:exact_expression_random} with that from simulations.
Since the evaluation complexity in Theorem~\ref{thm:exact_expression_random} grows rapidly with $N$, we consider a small network with $N=6$ and evaluate different combinations of $p$ and $\varepsilon$ under three backoff distributions: the deterministic backoff of duration $5$, the window-based discrete uniform backoff on $\{0,\dots,10\}$, and the truncated discrete Gaussian backoff on $\{0,\dots,10\}$ centered at $5$ with $\sigma = 1.5$.
For the deterministic backoff, we also include the approximate analysis in~\cite{Fantcom2025} for comparison.
As expected, the theoretical results in Theorem~\ref{thm:exact_expression_random} accurately match the simulation results in all cases.
For all the backoff distributions, the AAoI initially decreases as $p$ increases, since fresher updates can be delivered more frequently; as $p$ increases further, the deterministic backoff exhibits a noticeable AAoI increase, whereas the others exhibit a nearly flat AAoI after reaching their respective minima. 
This difference is mainly due to a stronger post-collision synchronization of the deterministic backoff.
Note that the approximate analysis in~\cite{Fantcom2025} exhibits noticeable mismatches in some cases, because its Brownian-motion-process-based modeling does not fully characterize the strong temporal dependence induced by the deterministic backoff.

\subsection{Performance of Asymptotically Optimal GBA}

\begin{figure}[htbp]
    \centering
    \includegraphics[width = 0.7\linewidth]{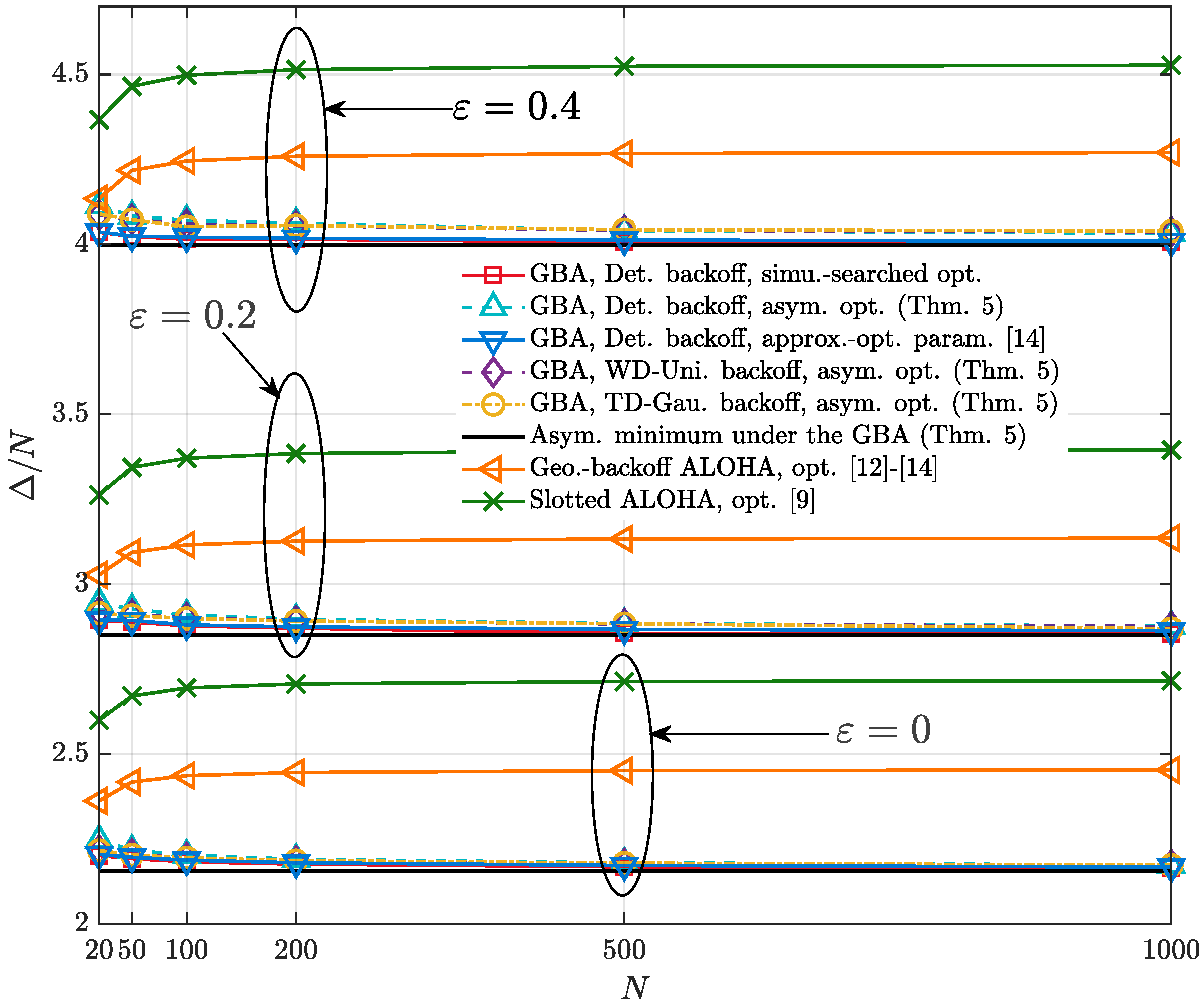}
    \caption{{Normalized AAoI under different feedback-free schemes for finite-$N$ networks with different $\varepsilon$.}}
    \label{fig:asymptotic_N}
\end{figure}

Fig.~\ref{fig:asymptotic_N} compares the simulated normalized AAoI, $\nicefrac{\Delta}{N}$, of different feedback-free schemes for finite-$N$ systems.
As introduced in Section~\ref{subsec:optimal_backoff_examples}, we adopt the deterministic, window-based discrete uniform, and truncated discrete Gaussian backoff mechanisms satisfying~\eqref{eq:uniform}--\eqref{eq:Gaussian_condition} for designing asymptotically optimal GBA, respectively.
They share the same 
$h_c = \operatorname{round} \Big(
\nicefrac{N}{1 + W_0 \left(\frac{\varepsilon-1}{2e}\right)} \Big)$
and $p = \nicefrac{\log N}{N}$.
The latter two share the same $w = \operatorname{round}(\sqrt{N})$, and only the latter uses $\sigma = \sqrt{N}$.
As expected, we observe that $\nicefrac{\Delta}{N}$ of these schemes approaches $\lim_{N\to\infty} \nicefrac{\Delta^*_\mathrm{GBA}}{N}$ as $N$ increases, with a gap of only $\mathrm{0.63}\% - \mathrm{4.26}\%$, which not only supports the sufficient conditions in Theorem~\ref{thm:asymptotic_optimal_random_backoff}, but also indicates that the asymptotic results are informative for finite-$N$ systems.
We further observe that, under deterministic backoff, the asymptotically optimal GBA is only $0.41\%$–$2.05\%$ and $0.25\%$–$1.96\%$ away in AAoI from the GBA with simulation-searched optimal parameters and that with the approximation-optimized parameters of~\cite{Fantcom2025}, respectively. 
The asymptotically optimal parameters thus perform well even beyond the asymptotic regime. 
Note that these two benchmarks achieve their marginal gains only through exhaustive parameter search, whose cost far exceeds the $\mathcal O(1)$ complexity of our closed-form design.
Compared with the optimal geometric-backoff ALOHA scheme~\cite{Buratto2025CL, Fantcom2025, Ngo2025Tcom} and the optimal slotted ALOHA (no backoff)~\cite{Yates2017ISIT}, all the three asymptotically optimal GBA schemes achieve substantially lower AAoI for all the cases, with reductions of up to $\mathrm{11.40}\%$ and $\mathrm{19.97}\%$, respectively.
This advantage not only confirms the more reasonable prioritization in our design, but also further validates Theorem~\ref{thm:asymptotic_optimal_random_backoff} since neither truncated geometric backoff nor no backoff satisfies the sufficient conditions in Theorem~\ref{thm:asymptotic_optimal_random_backoff}.
We further observe that all the gaps decrease as $\varepsilon$ increases, since channel errors increasingly dominate the transmission outcomes, thereby weakening the impact of backoff design.

\section{Conclusions}
\label{sec: conclusions}
To explore the potential of prioritizing users to reduce the AAoI in feedback-free random access over an unreliable channel,
this paper has investigated the GBA protocol that introduces a general backoff rule into the slotted ALOHA.
Using its unique structural properties, both exact and asymptotic analyses of the AAoI have been presented.
Furthermore, we have established a closed-form expression for the scaling of the minimum achievable asymptotic AAoI with the network size $N$ and a set of closed-form sufficient conditions on the access parameters for achieving it. 
In addition, we have established two lower bounds on the AAoI achievable under feedback-free random access, showing that the residual gap between the scaling and the second bound is confined to $[0.796,0.859)$ for all possible channel error probabilities.
Simulation results indicate that, when applied to finite-$N$ networks, asymptotically optimal GBA exhibits superior AAoI performance relative to existing feedback-free protocols~\cite{Yates2017ISIT, Buratto2025CL, Ngo2025Tcom, Fantcom2025}.

Our results not only theoretically quantify the gain of introducing a backoff mechanism and the penalty incurred by the absence of feedback, but also provide simple practical solutions for protocol design without feedback.
These findings offer system-level design guidelines for choosing between implementing feedback mechanisms and allocating additional wireless resources.
The novel methodology developed in this paper can be extended to investigate the AAoI of more general feedback-free protocols under transmission rate constraints, more general arrival processes, or more advanced physical layer techniques. 
Moreover, the backoff design philosophy underlying the GBA can also be embedded into delayed or erroneous feedback scenarios~\cite{ZhaoTWC2026, Ince2026ICCWS}; in conjunction with AoI-threshold-based access~\cite{Yavascan2021JSAC, Chen2022TIT,  Zhu2025Tcom, Zhang2026tcom}, it provides a promising direction toward more advanced protocol design with simple parameters.

\appendices

\section{Proof of Lemma~\ref{lemma:asymptotic_success_prob_random}}
\label{prooflemma:asymptotic_success_prob_random}

From~\eqref{eq:pi_X_random}, we have
\begin{align}
\lim_{N\to\infty} N \pi_0^{\bm X} p
= \lim_{N\to\infty} \frac{ 1 }{ \frac{1}{Np} + \frac{\mathbb E[H]}{N} }
= \frac{ 1 }{ 1/\widehat p_\infty + \widehat{\mu}_\infty },
\label{eq:Npi0p_random}
\end{align}
which will be used throughout the following analysis for different scaling regimes with different
$\widehat{\mu}_{\infty}$, $\widehat p_{\infty}$, and $p_{\infty}$.

Consider the first case in~\eqref{eq:qcases_random} where
\(
\widehat{\mu}_\infty=0
\)
and
\(
\widehat p_\infty=\infty
\).
From~\eqref{eq:Npi0p_random}, we have
\(
\lim_{N\to\infty} N\pi_0^{\bm X}p = \infty.
\)
Hence, we obtain
\(
0 \leq \lim_{N\to\infty}
\left( 1-\pi_0^{\bm X}p \right)^{N-1}
\leq \lim_{N\to\infty} e^{-(N-1)\pi_0^{\bm X}p}
= 0,
\)
and then 
\(
\lim_{N\to\infty} \mathbb E[Q_t] = 0.
\)
Furthermore, since $2-p\geq1$, we have
\[
0 \leq \lim_{N \to \infty}
\left( 1 - (2 - p)\pi_0^{\bm X}p \right)^{N-1}
\leq
\lim_{N \to \infty} \left( 1-\pi_0^{\bm X}p \right)^{N-1}
= 0.
\]
Meanwhile,
\(
\lim_{N \to \infty}
\left( 1-\pi_0^{\bm X}p \right)^{2(N-1)}
= 0.
\)
Thus, from~\eqref{eq:proof_mean_var_q_random}, we obtain
\(
\lim_{N\to\infty} \operatorname{Var}[Q_t] = 0.
\)

Consider the second case in~\eqref{eq:qcases_random} where
\(
\widehat{\mu}_\infty=\infty
\)
or
\(
\widehat p_\infty=0
\).
From~\eqref{eq:Npi0p_random}, we have
\(
\lim_{N\to\infty} N\pi_0^{\bm X}p = 0.
\)
Hence,
\(
\lim_{N\to\infty} \left( 1-\pi_0^{\bm X}p \right)^{N-1}
= 1,
\)
which gives
\(
\lim_{N\to\infty} \mathbb E[Q_t] = 1-\varepsilon.
\)
Moreover,
\(
\lim_{N\to\infty} (2-p)N\pi_0^{\bm X}p = 0,
\)
and therefore both terms in~\eqref{eq:proof_mean_var_q_random} converge to one.
Thus,
\(
\lim_{N\to\infty} \operatorname{Var}[Q_t] = 0.
\)

Consider the third case in~\eqref{eq:qcases_random} where
\(
\widehat{\mu}_\infty \in [0,\infty),
\widehat p_\infty \in (0,\infty).
\)
We necessarily have
\(
\lim_{N\to\infty}p = 0.
\)
From~\eqref{eq:Npi0p_random}, we obtain
\(
\lim_{N\to\infty} N \pi_0^{\bm X} p
= \frac{ \widehat p_\infty }
{ 1 + \widehat{\mu}_\infty \widehat p_\infty }
\in (0, \infty).
\)
It follows that
\(
\lim_{N\to\infty} \mathbb E[Q_t]
= (1-\varepsilon) e^ {  - \frac{ \widehat p_\infty }{ 1 + \widehat{\mu}_\infty \widehat p_\infty } } .
\)
Moreover,
\(
\lim_{N\to\infty} (2-p) N \pi_0^{\bm X} p
= \frac{ 2\widehat p_\infty }
{1 + \widehat{\mu}_\infty \widehat p_\infty }
\)
since $\lim_{N \to \infty} p = 0$.
Hence,
\begin{align}
\lim_{N\to\infty} \left( 1 - (2 - p) \pi_0^{\bm X} p \right)^{N-1}
& = e^{ - \frac{ 2\widehat p_\infty } 
{ 1 + \widehat{\mu}_\infty \widehat p_\infty } }, \\
\lim_{N\to\infty} \left( 1 - \pi_0^{\bm X} p \right)^{2(N-1)}
& = e^{ - \frac{ 2\widehat p_\infty } 
{ 1 + \widehat{\mu}_\infty \widehat p_\infty } }.
\end{align}
Thus, we obtain
\(
\lim_{N\to\infty} \operatorname{Var}[Q_t] = 0.
\)

Finally, consider the cases where
\(
\widehat{\mu}_\infty \in(0,\infty),
\widehat p_\infty = \infty.
\)
From~\eqref{eq:Npi0p_random}, we have
\(
\lim_{N\to\infty} N\pi_0^{\bm X}p
= \frac{ 1 }{ \widehat{\mu}_\infty },
\)
and hence
\(
\lim_{N\to\infty} \mathbb E[Q_t]
= (1-\varepsilon) e^{-1/\widehat{\mu}_\infty}.
\)
For the last case in~\eqref{eq:qcases_random}, where
$p_\infty=0$, we have
\(
\lim_{N\to\infty} (2 - p) N \pi_0^{\bm X} p
= \frac{ 2 }{ \widehat{\mu}_\infty }.
\)
So,
\begin{align}
\lim_{N\to\infty} \left(1 - (2 - p)\pi_0^{\bm X} p \right)^{N-1}
= \lim_{N\to\infty} \left(1 - \pi_0^{\bm X} p \right)^{2(N-1)}
= e^{-2/\widehat{\mu}_\infty}.
\end{align}
Hence, we obtain
\(
\lim_{N\to\infty} \operatorname{Var}[Q_t]
= 0.
\)
For the case in~\eqref{eq:conditionhold_random}, where
$p_\infty\in(0,1)$, we have
\(
\lim_{N\to\infty} (2-p) N\pi_0^{\bm X}p
= \frac{ 2-p_\infty }{ \widehat{\mu}_\infty }.
\)
Then, we have
\begin{align}
\lim_{N\to\infty} \left(1 - (2 - p)\pi_0^{\bm X}p \right)^{N-1}
& = e^{-(2-p_\infty)/\widehat{\mu}_\infty}, \notag \\
\lim_{N\to\infty} \left(1 - \pi_0^{\bm X} p \right)^{2(N-1)}
& = e^{-2/\widehat{\mu}_\infty}.
\end{align}
Consequently,
\(
\lim_{N\to\infty} \operatorname{Var}[Q_t]
= (1 - \varepsilon)^2
\left(e^{-(2-p_\infty)/\widehat{\mu}_\infty}
- e^{-2/\widehat{\mu}_\infty} \right) > 0,
\)
since
\(
\widehat{\mu}_\infty \in(0,\infty),
p_\infty\in(0,1).
\)

Therefore, except for the case in~\eqref{eq:conditionhold_random}, we have
\(
\lim_{N\to\infty} \operatorname{Var}[Q_t] = 0.
\)

For any $\kappa > 0$, Chebyshev's inequality~\cite{1950Introtoprobatheory} gives
\begin{align}
\Pr \left( \left| Q_t - \mathbb E[Q_t] \right| \geq \kappa \right)
\leq \frac{\operatorname{Var}[Q_t]}{\kappa^2}.
\end{align}
Hence, in the stationary regime, if
\(
\lim_{N\to\infty} \operatorname{Var}[Q_t] = 0,
\)
then
\(
Q_t-\mathbb E[Q_t] \xrightarrow[N \to \infty]{\mathrm{Pr}} 0.
\)
Combining this with the limiting values of $\mathbb E[Q_t]$ derived above completes the proof.

\section{Proof of Lemma~\ref{lem:case2_failure_run_random_equalty}}
\label{prooflem:case2_failure_run_random_equalty}

For $m \geq 2$, let
\(
\{\ell_{k_0}, \ldots, \ell_{k_0 + m -1}\}
\)
denote arbitrary $m$ consecutive transmission instants of the tagged user indexed by $n$ in the stationary regime.
For each non-tagged user $j \in \mathcal N \setminus \{n\}$, define its transmission decision vector over these instants as
\begin{equation}
\bm D_j \triangleq
\left( \mathbbm 1_{ \{D_{j,\ell_{k_0}}=1\} }, \ldots, \mathbbm 1_{ \{D_{j,\ell_{k_0 + m - 1}} = 1\} } \right)
\in \{0,1\}^m.
\label{eq:vector_vector_case2_random}
\end{equation}
Conditional on the given $\{\ell_k\}_{k = k_0}^{k_0 + m -1}$, the transmission decision vectors $\{\bm D_j\}_{j\in\mathcal N\setminus\{n\}}$ of different non-tagged users are i.i.d., since the access-state processes of different users are mutually independent.
For each $\bm d \triangleq (d_{\ell_k})_{k = k_0}^{k_0 + m - 1} \in\{0,1\}^m$, let
\(
r_{\bm d} \triangleq
\Pr \left( \bm D_j = \bm d \middle| \{\ell_k\}_{k=k_0}^{k_0 + m -1} \right),
\)
and let
\(
C_{\bm d} \triangleq
\sum_{j\in\mathcal N \setminus \{n\}}
\mathbbm 1_{ \{\bm D_j = \bm d\} }
\)
denote the number of non-tagged users whose transmission decision vector equals $\bm d$.
Then, we have
\begin{align}
\{C_{\bm d}\}_{\bm d\in\{0,1\}^m} \sim
\operatorname{Multinomial}
\left( N-1, \{r_{\bm d}\}_{\bm d\in\{0,1\}^m} \right).
\label{eq:multinomial_vector_counts_random}
\end{align}
We approximate the multinomial pattern counts by a collection of independent Poisson random variables and show at the end of the proof that the approximation error vanishes as $N \to \infty$.
Specifically, for each $\bm d \neq \bm 0$, we introduce mutually independent Poisson random variables
\begin{align}
\widetilde C_{\bm d} \sim
\operatorname{Poisson} \left( (N - 1) r_{\bm d} \right).
\label{eq:Poissonapproximation_random}
\end{align}
Let
\(
E_{\ell_k} \sim \operatorname{Bernoulli}(\varepsilon)
\)
denote the channel-error indicator in slot $\ell_k$.
With the Poissonized pattern counts $\{\widetilde C_{\bm d}\}_{\bm d\neq\mathbf 0}$, define
\begin{align}
\widetilde S_{\ell_k} =
\begin{cases}
1, & \text{if } \mathbbm  \sum_{\bm d: d_{\ell_k} = 1} \widetilde C_{\bm d} = 0 \text{ and } E_{\ell_k} = 0, \\
0, & \text{otherwise.}
\end{cases}
\label{eq:Ftilde_case2_random}
\end{align}
For each $k \in\{ k_0, \ldots, k_0 + m - 1 \}$, by the superposition property of independent Poisson random variables, by~\eqref{eq:Poissonapproximation_random}, we have
\begin{align}
\sum_{\bm d: d_{\ell_k} = 1} \widetilde C_{\bm d}
\sim \operatorname{Poisson}
\Big( (N-1) \sum_{\bm d:d_{\ell_k}=1} r_{\bm d} \Big).
\label{eq:poissonized_interferer_sum_random}
\end{align}
It follows that
\begin{align}
\Pr \left( \widetilde S_{\ell_k} = 0 \middle| \{\ell_k\}_{k=k_0}^{k_0 + m -1} \right)
& = 1 - \Pr \left( \widetilde S_{\ell_k} = 1 \middle| \{\ell_k\}_{k=k_0}^{k_0 + m -1} \right) \notag \\
& = 1 - (1-\varepsilon) e^{ -(N-1) \sum_{\bm d:d_{\ell_k}=1}
r_{\bm d} } 
= 1 - (1-\varepsilon) e^{-(N-1)\pi_0^{\bm X}p},
\label{eq:poisson_success_marginal_random}
\end{align}
since
\(
\sum_{\bm d:d_{\ell_k}=1} r_{\bm d}
= \Pr \left( D_{j,\ell_k}=1 \middle| \{\ell_k\}_{k=k_0}^{k_0 + m -1} \right)
= \pi_0^{\bm X}p.
\)

To derive a lower bound on the probability of $m$ consecutive transmission failures, we next establish the association of the Poissonized failure indicators $\{1-\widetilde S_{\ell_k}\}_{k=k_0}^{k_0+m-1}$ as follows.
Conditional on the tagged user's transmission instants $\{\ell_k\}_{k=k_0}^{k_0+m-1}$, the Poissonized pattern counts $\{\widetilde C_{\bm d}\}_{\bm d\neq\mathbf 0}$ and the channel-error indicators $\{E_{\ell_k}\}_{k=k_0}^{k_0+m-1}$ are mutually independent.
Since independent random variables are associated~\cite[Thm.~2.1]{EsaryProschanWalkup1967}, these underlying random variables form
an associated family.\footnote{
A family of random variables is said to be associated if the covariance between any two coordinatewise non-decreasing functions of these variables is nonnegative~\cite{EsaryProschanWalkup1967}.
}
For each $k$, from~\eqref{eq:Ftilde_case2_random}, the Poissonized failure indicator can be given by $1 - \widetilde S_{\ell_k}$.
Note that increasing any Poissonized transmission pattern count $\widetilde C_{\bm d}$ or channel-error indicator cannot turn a failed transmission into a successful one.
Thus, each Poissonized failure indicator is a coordinatewise non-decreasing function of the underlying random variables.
Since non-decreasing functions of associated random variables remain associated~\cite{EsaryProschanWalkup1967}, the Poissonized failure indicators $\{1-\widetilde S_{\ell_k}\}_{k=k_0}^{k_0+m-1}$ are also associated.
Consequently, by~\eqref{eq:poisson_success_marginal_random}, we have
\begin{align}
\Pr \left( \widetilde S_{\ell_{k_0}} = \cdots = \widetilde S_{\ell_{k_0 + m - 1}} = 0 \middle| \{\ell_k\}_{k=k_0}^{k_0 + m - 1} \right)
& \geq \prod_{k = k_0}^{k_0 + m - 1} \Pr
\left( \widetilde S_{\ell_k}=0 \middle| \{\ell_k\}_{k=k_0}^{k_0 + m -1} \right)  \notag\\
& = \left[ 1 - (1-\varepsilon) e^{-(N-1)\pi_0^{\bm X}p} \right]^m.
\label{eq:poisson_failure_association_random}
\end{align}

It remains to show that the Poissonized system is asymptotically equivalent to the original system as $N \to \infty$ in the stationary regime.
By the Poisson approximation to the multinomial distribution~\cite{McDonald1980Poisson}, we have
\begin{align}
d_{\mathrm{TV}}
\left( 
\operatorname{Law}
\big( \{C_{\bm d}\}_{\bm d\neq\mathbf 0} \big),
\operatorname{Law}
\big( \{\widetilde C_{\bm d}\}_{\bm d\neq\mathbf 0} \big)
\right) 
\leq
(N-1) \Big( \sum_{\bm d\neq\mathbf 0} r_{\bm d} \Big)^2,
\label{eq:multinomial_poisson_tv_random}
\end{align}
where $d_{\mathrm{TV}}(\cdot,\cdot)$ denotes the total variation distance~\cite{GraczykLapidothWigger2022} between two distributions, and $\operatorname{Law}(\cdot)$ denotes the joint distribution of the enclosed random variables.
Using Boole's inequality yields
\begin{align}
\sum_{\bm d\neq\mathbf 0} r_{\bm d}
= \Pr \left( \bigcup_{k = k_0}^{k_0 + m - 1} \{D_{j,\ell_k}=1\} \middle| \{\ell_k\}_{k=k_0}^{k_0 + m -1} \right)
\leq \sum_{k = k_0}^{k_0 + m -1} \Pr( D_{j,\ell_k}=1 )
= m \pi_0^{\bm X} p.
\label{eq:rho_case2_random}
\end{align}
Then, for each finite $m \ge 2$, since
\(
\lim_{N\to\infty}(N - 1) \pi_0^{\bm X} p = \frac{1}{\widehat{\mu}_{\infty}} \in (0,\infty),
\)
by~\eqref{eq:conditionhold_random},
we have
\begin{align}
\lim_{N\to\infty} (N-1)\left(m\pi_0^{\bm X}p\right)^2
=
\lim_{N\to\infty} \frac{ m^2\left[(N-1)\pi_0^{\bm X}p\right]^2 }{ N-1 }
= 0.
\label{eq:approx_error_random}
\end{align}
By~\eqref{eq:Ftilde_case2_random}, the Poissonized pattern counts $\{\widetilde C_{\bm d}\}_{\bm d\neq\bm 0}$ serve as the input, and the corresponding failure indicators $\{1-\widetilde S_{\ell_k}\}_{k=k_0}^{k_0+m-1}$ serve as the output.
The same relation holds for the original system by replacing $\widetilde C_{\bm d}$ with $C_{\bm d}$ and $\widetilde S_{\ell_k}$ with $S_{\ell_k}$.
Thus, conditional on the tagged user's transmission instants, the original and Poissonized pattern counts are mapped to their respective failure indicators through the same channel with independent channel-error indicators.
The data-processing inequality for total variation distance~\cite[Remark~1.1]{GraczykLapidothWigger2022} then gives
\begin{align}
&\left| \Pr\left( S_{\ell_{k_0}} = \cdots = S_{\ell_{k_0+m-1}} = 0 \middle| \{\ell_k\}_{k=k_0}^{k_0+m-1} \right)
- \Pr\left( \widetilde S_{\ell_{k_0}}=\cdots = \widetilde S_{\ell_{k_0+m-1}}=0 \middle| \{\ell_k\}_{k=k_0}^{k_0+m-1} \right) \right| \notag\\
&\leq
d_{\mathrm{TV}}\left(
\operatorname{Law}
\left( \{C_{\bm d}\}_{\bm d\neq\mathbf 0}
\right),
\operatorname{Law}
\left(\{\widetilde C_{\bm d}\}_{\bm d\neq\mathbf 0}
 \right)
\right) \notag \\
& \leq (N - 1) (m\pi_0^Xp)^2.
\label{eq:failure_tv_error_random}
\end{align}
Furthermore, we have
\begin{align}
&\left| \Pr\left( S_{\ell_{k_0}}=\cdots =S_{\ell_{k_0+m-1}}=0
\right) - \Pr\left( \widetilde S_{\ell_{k_0}}=\cdots =\widetilde S_{\ell_{k_0+m-1}}=0 \right) \right| \notag\\
& =
\left| \mathbb E\left[ \Pr\left( S_{\ell_{k_0}}=\cdots =S_{\ell_{k_0+m-1}}=0 \middle| \{\ell_k\}_{k=k_0}^{k_0+m-1} \right)
- \Pr\left( \widetilde S_{\ell_{k_0}}=\cdots =\widetilde S_{\ell_{k_0+m-1}}=0 \middle| \{\ell_k\}_{k=k_0}^{k_0+m-1} \right) \right] \right| \notag\\
&\leq
\mathbb E\left[ \left| \Pr\left( S_{\ell_{k_0}}=\cdots
=S_{\ell_{k_0+m-1}}=0 \middle| \{\ell_k\}_{k=k_0}^{k_0+m-1}
\right)
- \Pr\left( \widetilde S_{\ell_{k_0}}=\cdots =\widetilde S_{\ell_{k_0+m-1}}=0 \middle| \{\ell_k\}_{k=k_0}^{k_0+m-1} \right) \right| \right],
\label{eq:unconditional_failure_tv_error_random}
\end{align}
where the equality follows from the law of total expectation and the inequality follows from the triangle inequality.

Finally, from~\eqref{eq:poisson_failure_association_random},~\eqref{eq:approx_error_random}--\eqref{eq:unconditional_failure_tv_error_random}, we obtain~\eqref{eq:failure_run_lower_random}.

\section{ Proof of Lemma~\ref{lem:consecutive_failure_convergence} }
\label{proofoflemma_Phim}

For each $m \geq 1$, let
\(
\{\ell_{k_0}, \ldots, \ell_{k_0 + m -1}\}
\)
denote arbitrary $m$ consecutive transmission instants of the tagged user in the stationary regime.
Let $\mathcal F_{m}$ denote the event that the transmissions of the tagged user at instants $\{\ell_{k}\}_{k = k_0}^{k_0 + m - 1}$ all fail. 
Note that $\mathcal F_0 \triangleq \Omega$ denotes the sure event with $\Phi_0 = \Pr(\mathcal F_0) = 1$.
Then, by~\eqref{eq:phim_random}, for each $m \ge 1$, $\Phi_m$ can be expressed as
\begin{align}
\Phi_m = \mathbb E\left[ \mathbbm 1_{\mathcal F_{m}} \right]
& = \mathbb E\left[ \mathbbm 1_{\mathcal F_{m-1}} (1 - Q_{\ell_{k_0+m-1}}) \right] \label{eq: PhimQ} \\
&= (1 - q(\hat\mu_\infty, \hat p_\infty))\Phi_{m-1} +
\mathbb E\left[ \mathbbm 1_{\mathcal F_{m-1}} (q(\hat\mu_\infty, \hat p_\infty) - Q_{\ell_{k_0+m-1}}) \right].
\label{eq:Phi_recursion_random}
\end{align}
Consequently, 
\begin{align}
&\left| \Phi_m - (1 - q(\hat\mu_\infty, \hat p_\infty))^m \right| \notag\\
& = \Big| (1 - q(\hat\mu_\infty, \hat p_\infty))\Phi_{m-1} 
- (1 - q(\hat\mu_\infty, \hat p_\infty))^m   
+
\mathbb E\left[ \mathbbm 1_{\mathcal F_{m-1}} (q(\hat\mu_\infty, \hat p_\infty) - Q_{\ell_{k_0+m-1}}) \right] \Big|
\notag \\
&\leq
(1 - q(\hat\mu_\infty, \hat p_\infty)) \Big|\Phi_{m-1} - (1 - q(\hat\mu_\infty, \hat p_\infty))^{m-1} \Big|
+ \mathbb E\left[ \big| Q_{\ell_{k_0+m-1}} - q(\hat\mu_\infty, \hat p_\infty) \big| \right].
\label{eq: Phi_m_iteration}
\end{align}
Since the tagged user's access process is independent of the access processes of the remaining users, we have
\begin{align}
\mathbb E\left[ \left|Q_{\ell_k}-q(\hat\mu_\infty,\hat p_\infty)\right| \right]
= \mathbb E\left[ \left|Q_{\ell_{k_0}} - q(\hat\mu_\infty,\hat p_\infty)\right| \right],
\label{eq:Q_random_instant_expectation}
\end{align}
for each $k \in \{ k_0, \cdots,k_0 + m - 1 \}$.
Iterating~\eqref{eq: Phi_m_iteration} from $\Phi_0 = 1$, we obtain
\begin{align}
\left|\Phi_m-
\left(1-q(\hat\mu_\infty,\hat p_\infty)\right)^m\right| 
\leq \mathbb E\left[ \left|Q_{\ell_{k_0}} - q(\hat\mu_\infty,\hat p_\infty)\right| \right] \sum_{j=0}^{m-1} \left(1-q(\hat\mu_\infty,\hat p_\infty)\right)^j .
\label{eq:Phi_m_error_bound}
\end{align}

For each instant $\ell_{k_0}$ in the stationary regime, since $0 \leq Q_{\ell_{k_0}} \leq 1$ and $Q_{\ell_{k_0}} \xrightarrow[N\to\infty]{\Pr} q(\hat\mu_\infty,\hat p_\infty)$, the sequence $\{Q_{\ell_{k_0}}\}_{N \geq 1}$ is uniformly integrable. 
Using the Vitali convergence theorem~\cite[Thm.~4.6.3]{Durrett2019} yields
\begin{align}
\lim_{N\to\infty}
\mathbb E\left[ \left|Q_{\ell_{k_0}}-q(\hat\mu_\infty,\hat p_\infty)\right| \right]
= 0.
\label{eq:Qt_L1_convergence}
\end{align}
Consequently, by~\eqref{eq:Phi_m_error_bound}--\eqref{eq:Qt_L1_convergence}, for each $m \ge 1$, we have
\begin{align}
&0\leq \limsup_{N\to\infty}
\left|\Phi_m - \left(1-q(\hat\mu_\infty,\hat p_\infty)\right)^m\right| \leq m \lim_{N\to\infty} \mathbb E\left[
\left|Q_{\ell_{k_0}} - q(\hat\mu_\infty,\hat p_\infty)\right|
\right]
=0,
\end{align}
since $q(\hat\mu_\infty,\hat p_\infty) \in [0,1]$.
This proves~\eqref{eq:consecutive_failure_convergence}.

\section{ Proof of~\eqref{eq: limNtoinftyPhim} }
\label{proofoflemmauniforminter}

We first establish a summable upper bound on $\Phi_m$ that is uniform for all sufficiently large $N$.
Under the GBA with the third and fourth cases in~\eqref{eq:qcases_random}, we have $\lim_{N \to \infty} p = 0$ and $\lim_{N \to \infty} (N - 1) \pi_0^X p < \infty$.
Thus, there exist constants $B<\infty$ and $N_0$ such that $p \leq 1/2$ and $(N - 1) \pi_0^X p \leq B$ for all $N \geq N_0$.
By H\"older's inequality~\cite[Thm.~1.5.2]{Durrett2019},
we obtain
\begin{align}
\Phi_{m-1} = \mathbb E[\mathbbm 1_{\mathcal F_{m-1}}]
& = \mathbb E[ (\mathbbm 1_{\mathcal F_{m-1}}Q_{\ell_{k_0+m-1}} )^{2/3} (\mathbbm 1_{\mathcal F_{m-1}}Q_{ \ell_{k_0 + m - 1} }^{-2})^{1/3} ] \notag \\
& \leq
\left( \mathbb E[\mathbbm 1_{\mathcal F_{m-1}}Q_{ \ell_{k_0 + m - 1} }] \right)^{2/3}
\left( \mathbb E[\mathbbm 1_{\mathcal F_{m-1}}Q_{ \ell_{k_0 + m - 1} }^{-2}] \right)^{1/3}.
\label{eq: Phim-1}
\end{align}
By~\eqref{eq:q_random}--\eqref{eq:Y0t_random}, for each $t$ in the stationary regime, when $N \ge N_0$, we have
\begin{align}
\mathbb E[Q_t^{-2}]
= \frac{ [1+\pi_0^X((1-p)^{-2}-1)]^{N-1} }{(1-\varepsilon)^2}
\leq \frac{e^{8(N-1)\pi_0^Xp}} {(1-\varepsilon)^2}
\leq \frac{e^{8B}}{(1-\varepsilon)^2} < \infty,
\label{eq:failure_inverse_moment}
\end{align}
since $(1-p)^{-2}-1\leq8p$ for $p\leq1/2$.
Let $K \triangleq \frac{e^{8B}}{(1-\varepsilon)^2}$.
By~\eqref{eq: Phim-1}--\eqref{eq:failure_inverse_moment}, we have
\begin{align}
    \Phi_{m-1} \leq K^{1/3} \left( \mathbb E[\mathbbm 1_{\mathcal F_{m-1}}Q_{ \ell_{k_0 + m - 1} }] \right)^{2/3}.
\end{align}
Consequently, by~\eqref{eq: PhimQ}, we obtain
\begin{align}
\Phi_m = \mathbb E[ \mathbbm 1_{\mathcal F_{m-1}} - \mathbbm 1_{\mathcal F_{m-1}} Q_{ \ell_{k_0 + m - 1} }]
\leq \Phi_{m-1} - K^{-1/2} \Phi_{m-1}^{3/2}.
\label{eq:failure_polynomial_recursion}
\end{align}
Since $\Phi_m\leq\Phi_{m-1}$, we have
\begin{align}
\Phi_m^{-1/2}-\Phi_{m-1}^{-1/2}
=
\frac{\Phi_{m-1}-\Phi_m}
{\sqrt{\Phi_m\Phi_{m-1}}
\left(\sqrt{\Phi_{m-1}}+\sqrt{\Phi_m}\right)}
\geq
\frac{\Phi_{m-1}-\Phi_m}
{2\Phi_{m-1}^{3/2}}
\geq\frac{K^{-1/2}}{2},
\label{eq:inverse_sqrt_increment}
\end{align}
where the last inequality follows from~\eqref{eq:failure_polynomial_recursion}.
Summing~\eqref{eq:inverse_sqrt_increment} over $j = 1, \ldots, m$ and using $\Phi_0 = 1$ yields
\begin{align}
\Phi_m^{-1/2}-1
=
\sum_{j=1}^{m}
\left(
\Phi_j^{-1/2}-\Phi_{j-1}^{-1/2}
\right)
\geq\frac{mK^{-1/2}}{2}.
\end{align}
Consequently, for each $m \ge 1$ and $N \geq N_0$, we have
\begin{align}
\Phi_m \leq \left(1 + \frac{mK^{-1/2}}{2}\right)^{-2}.
\label{eq:failure_uniform_polynomial}
\end{align}
Using the Basel series $\sum_{m=1}^{\infty}m^{-2}=\pi^2/6$ yields
\begin{align}
\sum_{m=1}^{\infty}\Phi_m
\leq \sum_{m=1}^{\infty}
\left(1+\frac{mK^{-1/2}}{2}\right)^{-2}
&\leq
{4K}
\sum_{m=1}^{\infty}\frac{1}{m^2}
= \frac{2K\pi^2}{3}
< \infty.
\end{align}
Therefore, by the dominated convergence theorem~\cite[Thm.~1.5.8]{Durrett2019} and Lemma~\ref{lem:consecutive_failure_convergence}, we obtain
\begin{align}
\lim_{N\to\infty} \sum_{m=1}^{\infty}\Phi_m
= \sum_{m=1}^{\infty} \lim_{N\to\infty}\Phi_m
= \sum_{m=1}^{\infty}(1 - q(\hat\mu_\infty,\hat p_\infty))^m
= \frac{1 - q(\hat\mu_\infty,\hat p_\infty)}{q(\hat\mu_\infty,\hat p_\infty)}.
\end{align}

\bibliography{main}

\end{document}